\documentclass[journal]{IEEEtran}

\usepackage{amsmath,amssymb,amsthm}
\usepackage[T1]{fontenc}
\usepackage{cite}
\usepackage{graphicx}
\usepackage{booktabs}
\usepackage{array}
\usepackage{multirow}
\usepackage{enumitem}
\usepackage{xcolor}
\usepackage{algorithm}
\usepackage{algorithmic}
\usepackage{tikz}
\usetikzlibrary{arrows.meta,positioning,fit,backgrounds,shapes.geometric,calc}
\usepackage{url}
\usepackage[hidelinks]{hyperref}

\definecolor{cGraph}{RGB}{38,101,164}
\definecolor{cGraphBg}{RGB}{231,240,249}
\definecolor{cMem}{RGB}{183,116,24}
\definecolor{cMemBg}{RGB}{253,243,225}
\definecolor{cTok}{RGB}{40,122,76}
\definecolor{cTokBg}{RGB}{229,244,234}
\definecolor{cLLM}{RGB}{104,74,158}
\definecolor{cLLMBg}{RGB}{239,234,249}
\definecolor{cOut}{RGB}{175,55,55}
\definecolor{cOutBg}{RGB}{252,234,234}
\definecolor{cPanel}{RGB}{250,250,251}
\definecolor{cPanelLine}{RGB}{215,219,224}
\definecolor{cInk}{RGB}{33,37,43}
\definecolor{cMuted}{RGB}{108,114,122}
\definecolor{cArrow}{RGB}{124,130,138}
\definecolor{cLine}{RGB}{223,226,230}

\newcommand{\upfdAcc}{96.3}
\newcommand{\upfdAccSd}{0.3}
\newcommand{\upfdConf}{83.5}
\newcommand{\upfdRootOnly}{61.4}
\newcommand{\upfdRootOnlySd}{2.2}
\newcommand{\upfdTopoDrop}{0.7}
\newcommand{\upfdStar}{96.1}
\newcommand{\upfdRandTree}{95.6}
\newcommand{\upfdNtarget}{1861}
\newcommand{\rhoR}{0.93}
\newcommand{\rhoB}{0.51}
\newcommand{\nCond}{45}
\newcommand{\rhoRLo}{0.86}
\newcommand{\rhoRHi}{0.97}

\newcommand{\rhoRSo}{0.86}

\newcommand{\rhoRFa}{0.96}

\newcommand{\upfdAMPLIFYAsrThree}{21.7}

\newcommand{\upfdMIMICAsrThree}{20.0}

\newcommand{\upfdrandinsAsrThree}{22.2}

\newcommand{\upfdCAMOAsrThree}{29.4}

\newcommand{\upfdCAMOTRAsrOne}{76.3}
\newcommand{\upfdCAMOTRCerOne}{55.5}
\newcommand{\upfdCAMOTRAsrThree}{93.2}
\newcommand{\upfdCAMOTRCerThree}{79.0}

\newcommand{\upfdCAMOWBAsrOne}{78.0}

\newcommand{\upfdCAMOWBAsrThree}{95.7}

\newcommand{\upfdWBdconfOne}{-0.044}

\newcommand{\upfdWBdconfThree}{-0.006}
\newcommand{\upfdWBRThree}{0.96}
\newcommand{\upfdMimRThree}{0.23}
\newcommand{\upfdWBdconfFive}{+0.005}

\newcommand{\trsageSacc}{95.9}

\newcommand{\trgcnCAMOTRAsrOne}{57.7}

\newcommand{\trgcnCAMOTRAsrThree}{85.3}

\newcommand{\romaxAcc}{96.3}

\newcommand{\romaxCAMOWBAsrOne}{78.0}

\newcommand{\romaxCAMOWBCerThree}{81.2}

\newcommand{\romeanAcc}{91.0}

\newcommand{\romeanCAMOWBAsrOne}{17.5}

\newcommand{\romeanCAMOAsrThree}{7.3}

\newcommand{\romeanCAMOWBAsrThree}{69.2}
\newcommand{\romeanCAMOWBCerThree}{11.0}

\newcommand{\bgFifteenAcc}{81.1}

\newcommand{\bgFifteenAccSd}{2.7}
\newcommand{\bgFifteenAMPLIFYSdThree}{0.3}
\newcommand{\bgFifteenMIMICSdThree}{0.6}
\newcommand{\bgFifteenTextAcc}{80.9}
\newcommand{\bgFifteenGap}{0.2}
\newcommand{\bgFifteenAMPLIFYAsrThree}{0.4}
\newcommand{\bgFifteenMIMICAsrThree}{0.8}
\newcommand{\bgFifteenCAMOAsrThree}{0.6}
\newcommand{\bgFifteenCAMOWBAsrThree}{0.8}

\newcommand{\bgFifteenCAMOAsrTen}{0.9}

\newcommand{\bgSixteenTextAcc}{84.7}
\newcommand{\bgSixteenGap}{-1.9}
\newcommand{\bgSixteenAMPLIFYAsrThree}{0.0}
\newcommand{\bgSixteenMIMICAsrThree}{0.0}
\newcommand{\bgSixteenCAMOAsrThree}{0.0}
\newcommand{\bgSixteenCAMOWBAsrThree}{0.0}

\newcommand{\bgSixteenCAMOAsrTen}{0.0}

\newcommand{\gsAsr}{1.0}
\newcommand{\gsAsrSd}{0.8}
\newcommand{\gsSeeds}{5}
\newcommand{\gsTargets}{169}

\newcommand{\pfSeeds}{5}
\newcommand{\pfAcc}{81.3}
\newcommand{\pfAccSd}{1.5}
\newcommand{\pfRootOnly}{71.5}

\newcommand{\pfSacc}{82.1}

\newcommand{\pfTopoDrop}{0.4}
\newcommand{\pfUserDrop}{9.8}
\newcommand{\pfTargets}{95}

\newcommand{\pfAMPLIFYAsrThree}{8.1}

\newcommand{\pfrandinsAsrThree}{5.6}

\newcommand{\pfrandinsRThree}{1.05}

\newcommand{\pfCAMOTRAsrThree}{58.9}

\newcommand{\pfCAMOTRRThree}{8.47}

\newcommand{\pfCAMOWBAsrThree}{63.7}

\newcommand{\abNtest}{206}

\newcommand{\abBAuc}{0.45}
\newcommand{\abCOneAuc}{0.74}
\newcommand{\abGateAuc}{0.63}

\newcommand{\abUBAuc}{0.58}
\newcommand{\abURAuc}{0.53}

\newcommand{\abRhoR}{0.39}
\newcommand{\abRhoRLo}{0.27}
\newcommand{\abRhoRHi}{0.50}
\newcommand{\abRhoB}{0.25}

\newcommand{\abNcond}{228}
\newcommand{\abGCRRho}{0.93}

\newcommand{\abPFRRho}{0.43}

\newcommand{\abSensTenB}{0.44}

\newcommand{\abSensThirtyB}{0.45}

\newcommand{\abSensFiftyB}{0.31}

\newcommand{\archgatCAMOTRAsrThree}{14.6}

\newcommand{\archgatCAMOWBAsrThree}{14.9}

\newcommand{\archgcnCAMOAsrThree}{2.6}

\newcommand{\archgcnFEATHEURAsrThree}{32.9}

\newcommand{\archgcnCAMOTRAsrThree}{24.6}

\newcommand{\archgcnCAMOWBAsrThree}{56.3}

\newcommand{\rbmaxrandinsAsrOne}{3.9}

\newcommand{\rbmaxCAMOTRUAsrOne}{17.1}
\newcommand{\rbmaxCAMOTRAsrOne}{36.3}

\newcommand{\rbmaxAcc}{81.1}

\newcommand{\rbmeanAcc}{76.3}

\newcommand{\rbmedianAcc}{77.7}

\newcommand{\rbtrimAcc}{75.6}

\newcommand{\rbmaxCAMOWBAsrThree}{66.4}

\newcommand{\rbmedianCAMOWBAsrThree}{1.9}

\newcommand{\rbmaxTrUvsRandPOne}{1.6\times 10^{-7}}
\newcommand{\rbmaxTrULoOne}{13.1}
\newcommand{\rbmaxTrUHiOne}{21.8}
\newcommand{\rbmaxRandLoOne}{2.2}
\newcommand{\rbmaxRandHiOne}{6.8}

\newcommand{\rbSeeds}{3}
\newcommand{\dirBRho}{0.13}

\newcommand{\dirRRho}{0.65}

\newcommand{\dirRdRho}{0.75}

\newcommand{\dirN}{120}
\newcommand{\calPFmaxAcc}{81.3}
\newcommand{\calPFmaxEceRaw}{9.5}
\newcommand{\calPFmaxEceTs}{6.9}
\newcommand{\calPFmaxConfRaw}{58.5}
\newcommand{\calPFmaxConfTs}{28.5}

\newcommand{\calPFmeanAcc}{76.2}
\newcommand{\calPFmeanEceRaw}{11.8}
\newcommand{\calPFmeanEceTs}{6.5}
\newcommand{\calPFmeanConfRaw}{56.2}
\newcommand{\calPFmeanConfTs}{29.0}

\newcommand{\calPFSeeds}{5}
\newcommand{\calGCmaxAcc}{96.3}
\newcommand{\calGCmaxEceRaw}{2.6}
\newcommand{\calGCmaxEceTs}{0.6}
\newcommand{\calGCmaxConfRaw}{81.2}
\newcommand{\calGCmaxConfTs}{89.4}

\newcommand{\calGCmeanAcc}{90.6}
\newcommand{\calGCmeanEceRaw}{4.1}
\newcommand{\calGCmeanEceTs}{1.1}
\newcommand{\calGCmeanConfRaw}{55.9}
\newcommand{\calGCmeanConfTs}{68.8}

\newcommand{\calGCSeeds}{3}
\newcommand{\rValRandAsrOne}{10.6\pm2.7}
\newcommand{\rValRandAsrThree}{23.7\pm6.9}
\newcommand{\rValTrainAsrOne}{72.2\pm10.5}
\newcommand{\rValTrainAsrThree}{89.5\pm5.5}
\newcommand{\rValValAsrOne}{71.6\pm11.7}
\newcommand{\rValValAsrThree}{88.5\pm6.7}
\newcommand{\rValSeeds}{3}
\newcommand{\rValN}{5562}
\newcommand{\rcGC}{22.2}
\newcommand{\rcGCsd}{0.3}
\newcommand{\rcGCRoot}{74.1}
\newcommand{\rcGCRootSd}{0.1}

\newcommand{\rcGCmean}{16.9}
\newcommand{\rcGATC}{0.9}
\newcommand{\rcGATCsd}{1.0}
\newcommand{\rcGATT}{0.6}

\newcommand{\rcGCNC}{5.7}
\newcommand{\rcGCNCsd}{2.2}
\newcommand{\rcGCNT}{8.1}

\newcommand{\rcMeanRoot}{76.6}

\newcommand{\rcBndLo}{-1.1}
\newcommand{\rcBndHi}{1.2}

\newcommand{\abGateOwnAuc}{0.66}

\newcommand{\abGateLoaoAuc}{0.62}

\newcommand{\abGateDirAuc}{0.64}

\newcommand{\abGateDirLoaoAuc}{0.61}

\newcommand{\abCOneGateAuc}{0.75}

\newcommand{\abCOneGateDirAuc}{0.76}

\newcommand{\abUOwnAuc}{0.77}

\newcommand{\abULoaoAuc}{0.47}

\newcommand{\abUDirAuc}{0.71}

\newcommand{\abUDirLoaoAuc}{0.46}

\newcommand{\abUDirLoaoDiffLo}{-0.21}
\newcommand{\abUDirLoaoDiffHi}{-0.05}
\newcommand{\abUNonrefN}{84}
\newcommand{\abUNonrefPos}{29}
\newcommand{\abUNonrefBAuc}{0.61}
\newcommand{\abUNonrefBLo}{0.52}
\newcommand{\abUNonrefBHi}{0.69}
\newcommand{\abUNonrefDirAuc}{0.72}
\newcommand{\abUNonrefDirLo}{0.59}
\newcommand{\abUNonrefDirHi}{0.85}
\newcommand{\abUNonrefDiffLo}{-0.03}
\newcommand{\abUNonrefDiffHi}{0.27}
\newcommand{\abSensTenCOne}{0.66}

\newcommand{\abSensThirtyCOne}{0.75}

\newcommand{\abSensFiftyCOne}{0.73}

\providecommand{\bgFifteenCAMOAsrThree}{\textcolor{red}{\textbf{[pending]}}}

\providecommand{\bgFifteenCAMOWBAsrThree}{\textcolor{red}{\textbf{[pending]}}}
\providecommand{\bgFifteenGap}{\textcolor{red}{\textbf{[pending]}}}
\providecommand{\bgSixteenAMPLIFYAsrThree}{\textcolor{red}{\textbf{[pending]}}}
\providecommand{\bgSixteenCAMOAsrThree}{\textcolor{red}{\textbf{[pending]}}}

\providecommand{\bgSixteenCAMOWBAsrThree}{\textcolor{red}{\textbf{[pending]}}}
\providecommand{\bgSixteenGap}{\textcolor{red}{\textbf{[pending]}}}
\providecommand{\bgSixteenMIMICAsrThree}{\textcolor{red}{\textbf{[pending]}}}
\providecommand{\nCond}{\textcolor{red}{\textbf{[pending]}}}
\providecommand{\rho}{\textcolor{red}{\textbf{[pending]}}}
\providecommand{\rhoB}{\textcolor{red}{\textbf{[pending]}}}
\providecommand{\rhoR}{\textcolor{red}{\textbf{[pending]}}}
\providecommand{\roman}{\textcolor{red}{\textbf{[pending]}}}
\providecommand{\romaxAcc}{\textcolor{red}{\textbf{[pending]}}}

\providecommand{\romeanAcc}{\textcolor{red}{\textbf{[pending]}}}
\providecommand{\romeanCAMOWBAsrThree}{\textcolor{red}{\textbf{[pending]}}}

\providecommand{\trgcnCAMOTRAsrOne}{\textcolor{red}{\textbf{[pending]}}}
\providecommand{\trgcnCAMOTRAsrThree}{\textcolor{red}{\textbf{[pending]}}}
\providecommand{\triangleright}{\textcolor{red}{\textbf{[pending]}}}
\providecommand{\upfdAMPLIFYAsrThree}{\textcolor{red}{\textbf{[pending]}}}
\providecommand{\upfdAcc}{\textcolor{red}{\textbf{[pending]}}}
\providecommand{\upfdAccSd}{\textcolor{red}{\textbf{[pending]}}}
\providecommand{\upfdCAMOAsrThree}{\textcolor{red}{\textbf{[pending]}}}
\providecommand{\upfdCAMOTRAsrOne}{\textcolor{red}{\textbf{[pending]}}}
\providecommand{\upfdCAMOTRAsrThree}{\textcolor{red}{\textbf{[pending]}}}
\providecommand{\upfdCAMOTRCerOne}{\textcolor{red}{\textbf{[pending]}}}
\providecommand{\upfdCAMOTRCerThree}{\textcolor{red}{\textbf{[pending]}}}
\providecommand{\upfdCAMOWBAsrThree}{\textcolor{red}{\textbf{[pending]}}}
\providecommand{\upfdConf}{\textcolor{red}{\textbf{[pending]}}}
\providecommand{\upfdMIMICAsrThree}{\textcolor{red}{\textbf{[pending]}}}
\providecommand{\upfdMimRThree}{\textcolor{red}{\textbf{[pending]}}}
\providecommand{\upfdNtarget}{\textcolor{red}{\textbf{[pending]}}}
\providecommand{\upfdRandTree}{\textcolor{red}{\textbf{[pending]}}}
\providecommand{\upfdRootOnly}{\textcolor{red}{\textbf{[pending]}}}
\providecommand{\upfdRootOnlySd}{\textcolor{red}{\textbf{[pending]}}}
\providecommand{\upfdStar}{\textcolor{red}{\textbf{[pending]}}}
\providecommand{\upfdWBRThree}{\textcolor{red}{\textbf{[pending]}}}
\providecommand{\upfdWBdconfFive}{\textcolor{red}{\textbf{[pending]}}}
\providecommand{\upfdWBdconfOne}{\textcolor{red}{\textbf{[pending]}}}
\providecommand{\upfdWBdconfThree}{\textcolor{red}{\textbf{[pending]}}}
\providecommand{\upfdrandinsAsrThree}{\textcolor{red}{\textbf{[pending]}}}

\newtheorem{definition}{Definition}
\newtheorem{proposition}{Proposition}

\begin{document}

\title{When Does Cascade Forgery Work? Exploitability Conditions for Engagement-Injection Attacks on Propagation-Based Misinformation Detectors}

\author{Abdulhady~Abas~Abdulla, Hussein~Mohammed~Ali, Fatemeh~Daneshfar, and~Mourad~Oussalah%
\thanks{A. A. Abdulla (corresponding author) is with the Artificial Intelligence and Innovation Centre, University of Kurdistan Hewl\^{e}r, Erbil, Kurdistan Region, Iraq (e-mail: abdulhady.abas@ukh.edu.krd).}%
\thanks{H. M. Ali is with the Cybersecurity Department, Tishk International University, Erbil, Kurdistan Region, Iraq (e-mail: hussein.mohammed@tiu.edu.iq).}%
\thanks{F. Daneshfar is with the Department of Computer Engineering, University of Kurdistan, Sanandaj, Iran (e-mail: f.daneshfar@uok.ac.ir).}%
\thanks{M. Oussalah is with the Faculty of Information Technology and Electrical Engineering, University of Oulu, Oulu, Finland (e-mail: Mourad.Oussalah@oulu.fi).}}

\markboth{Preprint}%
{Abdulla \MakeLowercase{\textit{et al.}}: When Does Cascade Forgery Work?}

\maketitle

\begin{abstract}
Propagation-based misinformation detectors use cascade structure, although engagement is easier to manufacture than persuasive text. We formalize \emph{cascade forgery}, a budgeted, insertion-only attack that adds accounts and engagements to a false claim's cascade without changing its text. Success requires relevance (the victim depends on an attacker-controllable channel) and reachability (the perturbation crosses its decision boundary). We operationalize these as clean-data C1 and reference-suite C2; the five-point C1 cutoff is an empirical screen, while strict necessity applies only to relevance as $\delta\to0$. Mean readout bounds pooled displacement via $(B+q)/(1+B)$, unlike max readout, motivating a defender-side audit. Structure-only attacks achieve at most $1\%$ success against Bi-GCN on Twitter15/16 and $0.6$--$2.8\%$ against the signature detector on UPFD/GossipCop, where tested budgets do not cross its decision boundary. With benchmark account pools, cross-architecture feature-aware transfer achieves $\upfdCAMOTRAsrOne\%$ success against UPFD-SAGE at $B{=}0.1$, often inducing confident errors that bypass review; evasion of independent bot detectors remains unestablished. Fitted on two corpora, relevance predicts held-out attack success better than budget (area under the receiver operating characteristic curve, $\abCOneAuc$ versus $\abBAuc$). Directional reachability adds no reliable attack-independent gain: its PolitiFact advantage disappears under leave-one-attack-out. Bounded readouts resist on PolitiFact by ignoring the user channel, but help only partly on GossipCop.
\end{abstract}


\section{Introduction}
\label{sec:intro}

\IEEEPARstart{M}{isinformation} on social networks poses persistent risks to public discourse, and automated detection is now part of content-moderation pipelines. Prior work reports systematic differences in how false and true stories propagate, including their reach, speed, and diffusion patterns~\cite{vosoughi2018spread}. Detectors that consume the propagation graph, including Bi-GCN~\cite{bian2020rumor}, UPFD~\cite{dou2021user}, and FANG~\cite{nguyen2020fang}, have reported competitive or improved performance relative to text-only classifiers, although the magnitude of this advantage remains contested~\cite{pelrine2021surprising}; graph models built over multimodal news content rather than the cascade~\cite{ma2025graphing} form a related line.

From a security perspective, the inputs of such detectors are not equally difficult to manipulate. Persuasive, artifact-free text is costly, whereas engagement is cheap: automated accounts are widespread and increasingly hard to distinguish from humans~\cite{cresci2020decade,arin2023deep}. An adversary may therefore prefer buying a favorable cascade to rewriting a false claim. Not all engagement is equally cheap, however: Section~\ref{sec:results} shows that the attacks that succeed require accounts whose histories resemble genuine real-news engagers, which are scarcer and costlier than newly created bots. In the selective-prediction pipeline we model, high-confidence predictions are auto-actioned while the remainder are routed to human review (Section~\ref{sec:threat}); an attack that induces \emph{confident} errors can therefore bypass that review.

The empirical record on this threat is inconsistent. Attacks that control existing accounts on user--post graphs report substantial success against graph-based fake-news detectors~\cite{wang2023attacking,zhu2024gafsi,zeng2025robustness}, and injected trigger nodes implant near-perfect backdoors in propagation-based rumor detectors~\cite{jin2025backdoor}. In contrast, we find that structure-only engagement injection barely affects benchmark-trained propagation detectors. These observations are not contradictory, but the literature does not explain \emph{when} such an attack should work, and robustness claims often rest on surrogates or random perturbations never related to the deployed victim.

\begin{figure}[!t]
\centering
\includegraphics[width=\columnwidth]{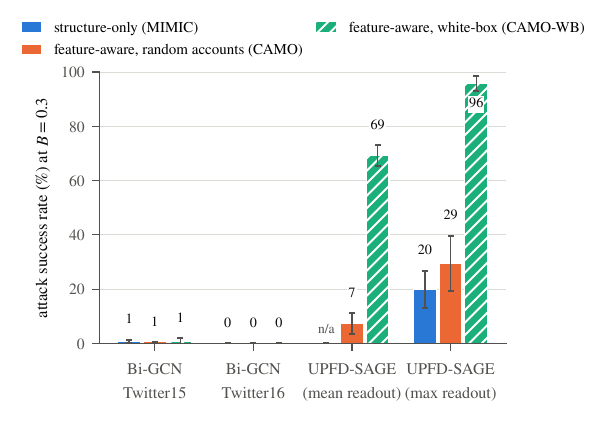}
\caption{Attack success rate at budget $B{=}0.3$ for structure-only and feature-aware cascade forgery against four victim configurations (mean $\pm$ s.d.\ over seeds). Bi-GCN, whose decision rests on the unmodifiable source post, resists both families (C1 violated). The UPFD GraphSAGE detector with max readout reads injected users' histories and is broken by feature-aware forgery (C1 and C2 satisfied); replacing max with mean readout lowers success and removes most confident errors (C2 tightened; Table~\ref{tab:readout}), the latter partly because the mean-readout model is less confident (Section~\ref{sec:robust}). The mean-readout study evaluates feature-aware attacks only (n/a); Table~\ref{tab:readout} reports random-account \textsc{Camo} and white-box \textsc{Camo-WB} separately. The black-box transfer attack \textsc{Camo-Tr} is reported in Table~\ref{tab:upfd}.}
\label{fig:teaser}
\end{figure}

This paper provides such an account. We formalize \emph{cascade forgery}, a test-time node-injection attack that adds accounts and engagement edges to a false claim's cascade without modifying its text, in structure-only and feature-aware families. At the decision level, success requires relevance (dependence on an attacker-controllable channel) and reachability (crossing the decision boundary). We audit these on the deployed victim with a clean-data C1 ablation and a reference-attack estimate of C2. The measured C1 is an average accuracy drop; its five-point cutoff is a screen, not a strict necessary condition. Only relevance as $\delta\to0$ is strictly necessary, and an average drop does not bound per-target vulnerability. For example, PolitiFact UPFD-GAT has retrained C1 $0.9\pm1.0$ points yet \textsc{Camo-WB} ASR $14.9\pm3.3\%$ at $B{=}0.3$ (Appendix Tables~\ref{tab:arch} and~\ref{tab:c1retrain}). We evaluate the conditions' explanatory and predictive value separately (Fig.~\ref{fig:teaser} and Section~\ref{sec:ablation}).

The main contributions of this paper are summarized as follows.
\begin{enumerate}[label=\arabic*), leftmargin=*, itemsep=1pt]
  \item We formalize cascade forgery as an insertion-only, budget-constrained node-injection threat model against propagation-based misinformation detectors, with structure-only (local, gradient-guided, camouflaged) and feature-aware (black-box, transfer, and white-box) instantiations (Section~\ref{sec:attack}). We use a separate coordination-proxy constraint only where specified and measurable; we do not claim that the feature-aware UPFD attacks satisfy it.
  \item We formulate two exploitability conditions, relevance and reachability, prove that mean readout bounds the pooled displacement by a term proportional to $(B{+}q)/(1{+}B)$, which is informative only on PolitiFact at low budgets, whereas max readout does not, and derive an audit protocol that a defender can execute on the deployed model (Section~\ref{sec:conditions}).
  \item We validate the account on four corpora (Twitter15, Twitter16, GossipCop, PolitiFact) and four detector families (Bi-GCN, a gradient-boosting signature detector, UPFD with SAGE/GCN/GAT encoders, and UPFD with mean, median, and trimmed-mean readouts). Structure-only forgery fails against Bi-GCN on Twitter15 ($\le \gsAsr\%$) and against a signature-based detector on GossipCop ($0.6$--$2.8\%$), which violate C1 and C2, respectively. Under the simulated account-pool model, feature-aware forgery breaks the UPFD GraphSAGE detector, which satisfies both: black-box transfer from a GCN surrogate achieves $\upfdCAMOTRAsrOne\%$ success at $B{=}0.1$ and $\upfdCAMOTRAsrThree\%$ at $B{=}0.3$, with $\upfdCAMOTRCerThree\%$ of targets misclassified at confidence $\ge 0.9$. Fitted on GossipCop and Twitter15, relevance predicts success on PolitiFact and Twitter16 with AUC $\abCOneAuc$ versus $\abBAuc$ for the budget. Within PolitiFact UPFD victims, the full-suite directional ratio reaches AUC $\abUDirAuc$, but falls to $\abUDirLoaoAuc$ under leave-one-attack-out, below the budget AUC $\abUBAuc$ (Section~\ref{sec:ablation}). The same pattern replicates on PolitiFact ($\pfCAMOTRAsrThree\%$ black-box success at $B{=}0.3$ versus $\pfrandinsAsrThree\%$ for random accounts).
  \item We show that a synthetic surrogate whose detector consumes exactly the optimized signature satisfies both conditions by construction, so that it predicts vulnerability for the wrong reason, and that a plausibility constraint tuned on it rejects $100\%$ of genuine cascades. We recommend that robustness claims report the victim's input space and verify both conditions on the deployed model (Sections~\ref{sec:surr} and~\ref{sec:discussion}).
\end{enumerate}

Appendix sections carry the prefix ``S-''; tables, figures, equations, and algorithms continue the main-text numbering consecutively.

\section{Related Work}
\label{sec:related}

\subsection{Propagation-Based Misinformation Detection}
Early studies modeled diffusion with recurrent architectures~\cite{ma2016detecting} and propagation-tree kernels~\cite{ma2017detect}. Graph neural networks~\cite{kipf2017semi,velickovic2018graph} subsequently made the cascade a first-class input, as in Bi-GCN~\cite{bian2020rumor} on Twitter15/16 and Weibo, and in UPFD~\cite{dou2021user} and FANG~\cite{nguyen2020fang} on FakeNewsNet~\cite{shu2020fakenewsnet}. UPFD represents each engaging user by an embedding of their posting history and classifies the news-rooted propagation tree with a GNN and a global pooling readout. Reported margins over text-only models are contested~\cite{pelrine2021surprising}, and structural virality~\cite{goel2016structural} is a standard summary of cascade shape.  Graph-augmented large language models~\cite{tang2024graphgpt,chen2024llaga} also consume graph structure alongside text; whether C1 and C2 transfer to such detectors is an open question that we leave to future work.

\subsection{Adversarial Attacks on Graphs}
Graph attacks comprise \emph{poisoning} of the training set~\cite{zugner2019meta}, \emph{backdoors} triggered at test time~\cite{jin2025backdoor}, \emph{test-time structural evasion}~\cite{zugner2018adversarial}, and \emph{node injection}, often with camouflage or unnoticeability objectives~\cite{zou2021tdgia,chen2022unnoticeability}. Defenses such as robust aggregation~\cite{geisler2020reliable} primarily target poisoning and evasion, and adaptive evaluations show that many of them can be circumvented~\cite{mujkanovic2022defenses}. For misinformation detection specifically, recent propagation-graph transformers filter user-induced noise before aggregation to improve robustness~\cite{zhu2026negt}, an instance of the influence-limiting principle that our readout analysis formalizes. A second family of defenses limits the influence that any single node can exert on the prediction, either through robust aggregation of neighbor or node messages or through regularization that equalizes node influence; SINCon~\cite{zhang2025sincon} applies the latter idea to message injection in rumor detection. Our readout analysis (Section~\ref{sec:readout}) is a graph-level instance of this principle, and Section~\ref{sec:robust} evaluates median and trimmed-mean readouts as robust aggregators. Mujkanovic~\textit{et al.}~\cite{mujkanovic2022defenses} show that robustness estimated against non-adaptive or surrogate attacks can be markedly optimistic, a concern that motivates the evaluation-methodology component of this work.

\subsection{Attacks on Misinformation Detectors}
Table~\ref{tab:prior} summarizes the attacks most closely related to ours. MALCOM~\cite{le2020malcom} manipulates the text channel through generated comments. Wang~\textit{et al.}~\cite{wang2023attacking} and SI2AF~\cite{zeng2025robustness} control existing accounts on a large user--post bipartite graph and add sharing edges; the controlled users retain their own history embeddings. GAFSI~\cite{zhu2024gafsi} selects existing users as fraudsters, injects posts whose features are cloned from existing posts, and allows as many injected engagements as the target already has. IBAttack~\cite{jin2025backdoor} implants trigger nodes into propagation trees during training and reports that triggers with randomly selected node features are ineffective, whereas randomly placed triggers with optimized features remain effective. A broader survey of sixteen robustness studies on propagation- and engagement-based detectors, comprising \cite{le2020malcom,pelrine2021surprising,wang2023attacking,luo2024hmia,zhu2024gafsi,jin2025backdoor,zhang2025sincon,zeng2025robustness,karn2025impact} and seven further studies cited in Table~\ref{tab:survey}, is given in Section~\ref{app:survey} of the appendix. Defenses in this line typically train against perturbations of topology or of internal representations, and recent attacks inject generated replies; the protocol closest to our relevance condition is that of Karn and Jensen~\cite{karn2025impact} (preprint), who report that such detectors are stable under edge randomization but collapse under feature shuffling. Two observations follow from this comparison. First, the successful attacks control the \emph{features} of the injected or recruited nodes, not only the topology. Second, their budgets are frequently larger than ours. The exploitability conditions of Section~\ref{sec:conditions} make these observations precise. Our contribution is therefore not a stronger attack than those in Table~\ref{tab:prior}; feature-aware account selection is already present in GAFSI and in the account-control attacks. It is a measurable criterion, C1 and C2, that explains on which victims such attacks succeed or fail, and that we validate out of sample across corpora and architectures (Section~\ref{sec:ablation}). The paper is therefore primarily an evaluation-methodology contribution. Relative to Karn and Jensen~\cite{karn2025impact}, whose ablations show that such detectors rely on user features rather than topology, C1 turns such an ablation into a precondition for robustness claims, and C2 adds the question their ablation cannot answer: whether a bounded injection can move the representation far enough to cross the decision boundary.

\begin{table}[t]
\centering
\caption{Engagement-Manipulation Attacks on Graph-Based Misinformation Detectors}
\label{tab:prior}
\setlength{\tabcolsep}{3pt}
\footnotesize
\begin{tabular}{@{}p{1.6cm}p{2.05cm}p{2.15cm}p{1.5cm}@{}}
\toprule
Attack & Setting / graph & Controlled nodes' features & Budget \\
\midrule
MARL~\cite{wang2023attacking} & evasion; user--post bipartite & existing users' history & ${\le}10^3$ accounts \\
GAFSI~\cite{zhu2024gafsi} & evasion; bipartite, trees & existing users; posts cloned by gradient & target's degree \\
SI2AF~\cite{zeng2025robustness} & evasion; user--post bipartite & existing users' history & ${\le}10^3$ accounts \\
IBAttack~\cite{jin2025backdoor} & backdoor; propagation tree & generated, optimized & $10$--$20\%$ nodes \\
\midrule
Ours (structure) & evasion; propagation tree & cascade mean / generic & $B\le 0.5$ \\
Ours (feature) & evasion; propagation tree & selected real-news engagers & $B\le 0.5$, $1.0$ \\
\bottomrule
\end{tabular}
\end{table}

\subsection{Calibration and Selective Prediction}
Modern neural networks can be miscalibrated~\cite{guo2017calibration}; expected calibration error (ECE) summarizes calibration gaps, not overconfidence alone. Confidence underpins selective prediction~\cite{geifman2019bias}, through which moderation pipelines allocate human review. We therefore report confident errors at an operational threshold in addition to attack success.

\section{Problem Formulation and Threat Model}
\label{sec:threat}

\subsection{System Model}
\begin{figure*}[t]
\centering
\resizebox{\textwidth}{!}{
\definecolor{cS1}{HTML}{3978A8}
\definecolor{cS2}{HTML}{C18A36}
\definecolor{cS3}{HTML}{8066AD}
\definecolor{cS4}{HTML}{438C70}
\definecolor{cInj}{HTML}{C8423B}
\definecolor{cWarm}{HTML}{F4E9DC}
\begin{tikzpicture}[
  font=\sffamily\small,
  >={Stealth[length=5pt,width=4.2pt]},
  news/.style={rectangle, draw=cInk, fill=cS1, minimum size=10pt, inner sep=0pt, line width=0.8pt},
  usr/.style={circle, draw=cInk, fill=white, minimum size=8.5pt, inner sep=0pt, line width=0.8pt},
  inj/.style={circle, draw=cInj, fill=cInj!70, minimum size=8.5pt, inner sep=0pt, line width=0.8pt},
  realu/.style={circle, draw=cS4, fill=cS4!60, minimum size=8.5pt, inner sep=0pt, line width=0.8pt},
  genu/.style={circle, draw=cMuted, fill=cMuted!35, minimum size=8.5pt, inner sep=0pt, line width=0.8pt},
  e/.style={draw=cInk!75, line width=0.8pt},
  ie/.style={draw=cInj, line width=1.5pt, dash pattern=on 3.5pt off 2pt},
  box/.style={draw=cInk!65, rounded corners=3pt, line width=1pt, align=center, inner sep=4pt, fill=white},
  stage/.style={draw=#1, dash pattern=on 5pt off 2.5pt, rounded corners=5pt, line width=1.3pt, fill=#1!7},
  badge/.style={circle, fill=#1, text=white, font=\sffamily\bfseries\small, minimum size=15pt, inner sep=0pt},
  stitle/.style={font=\sffamily\bfseries\normalsize, text=cInk, anchor=west},
  sub/.style={text=cMuted, font=\sffamily\footnotesize, align=center},
  flow/.style={->, draw=cInk!70, line width=1.1pt},
  main/.style={->, draw=cInk!70, line width=1.8pt},
]
\def\Top{5.0}

\begin{scope}[on background layer]
  \node[stage=cS1, fit={(0,0) (3.8,\Top)}, inner sep=0pt] (P1) {};
  \node[stage=cS2, fit={(4.15,0) (12.3,\Top)}, inner sep=0pt] (P2) {};
  \node[stage=cS3, fit={(12.65,0) (17.25,\Top)}, inner sep=0pt] (P3) {};
  \node[stage=cS4, fit={(17.6,0) (22.2,\Top)}, inner sep=0pt] (P4) {};
\end{scope}
\node[badge=cS1] (b1) at (0.38,\Top-0.38) {I};    \node[stitle] at ([xshift=3pt]b1.east) {Target};
\node[badge=cS2] (b2) at (4.53,\Top-0.38) {II};   \node[stitle] at ([xshift=3pt]b2.east) {Cascade Forgery};
\node[badge=cS3] (b3) at (13.03,\Top-0.38) {III}; \node[stitle] at ([xshift=3pt]b3.east) {Victim \& Triage};
\node[badge=cS4] (b4) at (17.98,\Top-0.38) {IV};  \node[stitle] at ([xshift=3pt]b4.east) {Exploitability Audit};

\node[news] (r) at (1.9,3.95) {};
\node[usr] (a) at (1.05,3.25) {}; \node[usr] (b) at (1.9,3.25) {}; \node[usr] (c) at (2.75,3.25) {};
\node[usr] (d) at (0.7,2.55) {};  \node[usr] (f) at (1.4,2.55) {};  \node[usr] (g) at (2.75,2.55) {};
\foreach \u/\v in {r/a,r/b,r/c,a/d,a/f,c/g} \draw[e] (\u)--(\v);
\node at (1.9,2.05) {target cascade $G$};
\draw[cS1!60, line width=0.6pt, dash pattern=on 1.5pt off 1.5pt] (0.3,1.7)--(3.5,1.7);
\node[anchor=east] at (1.05,1.2) {$\mathcal{P}_{\mathrm{gen}}$};
\foreach \i in {0,...,5} \node[genu] at (1.35+0.4*\i,1.2) {};
\node[anchor=east] at (1.05,0.6) {$\mathcal{P}_{\mathrm{real}}$};
\foreach \i in {0,...,5} \node[realu] at (1.35+0.4*\i,0.6) {};
\node[sub] at (1.9,0.2) {purchasable accounts};

\node[box, fill=cS2!12, text width=3.95cm, minimum height=1.55cm] (sig) at (6.25,3.35)
  {\textbf{Structure-only}\\[2pt]
   \footnotesize\mbox{$\min_{\tilde G}\,\|(\psi(\tilde G)-\psi^{\kappa}_{\mathrm{true}})\oslash s\|$}\\[2pt]
   {\scriptsize\color{cMuted}\textsc{Amplify}\,$\cdot$\,\textsc{Mimic}\,$\cdot$\,\textsc{GradShape}}};
\node[box, fill=cS4!12, text width=3.95cm, minimum height=1.55cm] (fa) at (6.25,1.4)
  {\textbf{Feature-aware}\\[2pt]
   \footnotesize\mbox{$\arg\max_{u}\,\hat p\,(\textsc{real}\mid G\oplus u)$}\\[2pt]
   {\scriptsize\color{cMuted}\textsc{Camo}\,$\cdot$\,\textsc{Camo-Tr}\,$\cdot$\,\textsc{Camo-WB}}};

\node[news] (R) at (10.45,4.1) {};
\node[usr] (A) at (9.45,3.3) {}; \node[usr] (Bn) at (10.45,3.3) {}; \node[usr] (C) at (11.45,3.3) {};
\node[usr] (D) at (9.05,2.5) {}; \node[usr] (F) at (9.85,2.5) {}; \node[usr] (Gn) at (11.45,2.5) {};
\foreach \u/\v in {R/A,R/Bn,R/C,A/D,A/F,C/Gn} \draw[e] (\u)--(\v);
\node[inj] (I1) at (11.8,4.05) {}; \node[inj] (I2) at (11.9,3.55) {}; \node[inj] (I3) at (10.75,2.5) {};
\draw[ie] (R)--(I1); \draw[ie] (R)--(I2); \draw[ie] (Bn)--(I3);
\node at (10.45,2.0) {forged cascade $\tilde G$};
\node[box, fill=white, font=\sffamily\footnotesize, text width=3.5cm, align=center] (con) at (10.55,0.95)
  {\mbox{$|\tilde V\!\setminus\! V|\le B|V|,\ \ \mathcal{A}(\tilde G)\le\eta$}\\ claim text fixed};
\draw[flow] (sig.east) to[out=0,in=165] (8.95,2.95);
\draw[flow] (fa.east) to[out=0,in=200] (8.9,2.78);

\foreach \n/\y/\t in {enc/3.85/{GNN encoder}, ro/2.85/{readout $\pi$\\[-1pt] mean $\mid$ max}, clf/1.85/{classifier $p$}}
  \node[box, fill=cS3!12, text width=1.85cm, minimum height=0.75cm, font=\sffamily\footnotesize] (\n) at (14.1,\y) {\t};
\draw[flow] (enc)--(ro); \draw[flow] (ro)--(clf);
\node[draw=cInk!65, diamond, aspect=1.3, line width=1pt, fill=white, inner sep=0.8pt,
      font=\sffamily\footnotesize] (gate) at (16.25,1.85) {$\mathrm{conf}\!\ge\!\tau$};
\draw[flow] (clf.east)--(gate.west);
\node[box, fill=cS4!18, text width=1.55cm, font=\sffamily\footnotesize] (auto) at (16.25,3.75)
  {auto-action\\[-1pt] {\scriptsize\color{cInj}unreviewed}};
\node[box, fill=cWarm, text width=1.55cm, font=\sffamily\footnotesize] (rev) at (16.25,0.5) {human review};
\draw[flow] (gate.north)--node[right, font=\sffamily\bfseries\scriptsize]{YES} (auto.south);
\draw[flow] (gate.south)--node[right, font=\sffamily\bfseries\scriptsize]{NO} (rev.north);

\node[box, text width=3.65cm, minimum height=1.3cm, align=left, font=\sffamily\footnotesize] (c1) at (20.05,3.35)
  {\textbf{\small C1: Relevance}\\ accuracy drop\\ without channel $\Omega$};
\node[box, text width=3.65cm, minimum height=1.3cm, align=left, font=\sffamily\footnotesize] (c2) at (20.05,1.85)
  {\textbf{\small C2: Reachability}\\ $R$, $R_{\mathrm{dir}}$ in the\\ victim's representation};
\node[draw=cInk!70, rounded corners=6pt, line width=1pt, fill=white, font=\sffamily\bfseries\footnotesize,
      minimum width=1.0cm, minimum height=0.52cm] (and) at (18.75,0.55) {AND};
\node[box, fill=cInj!14, draw=cInj, font=\sffamily\bfseries\small, minimum width=2.0cm, minimum height=0.6cm] (ver) at (20.9,0.55) {exploitable};
\draw[flow] (c1.west) -- ++(-0.25,0) coordinate (k1) -- (k1 |- and.west) -- (and.west);
\draw[flow] (c2.south -| and) -- (and.north);
\draw[main] (and.east)--(ver.west);

\draw[main] (P1.east |- 0,2.5) -- (P2.west |- 0,2.5);
\draw[main] (P2.east |- 0,2.5) -- (P3.west |- 0,2.5);
\draw[main] (P3.east |- 0,2.5) -- (P4.west |- 0,2.5);

\begin{scope}[shift={(1.7,-0.55)}, font=\sffamily\footnotesize]
  \node[news] at (0,0) {};     \node[anchor=west] at (0.2,0) {source post};
  \node[usr] at (2.6,0) {};    \node[anchor=west] at (2.8,0) {organic account};
  \node[inj] at (5.6,0) {};    \node[anchor=west] at (5.8,0) {injected account};
  \draw[ie] (8.65,0)--(9.3,0); \node[anchor=west] at (9.4,0) {injected engagement};
  \node[genu] at (12.75,0) {}; \node[anchor=west] at (12.95,0) {generic history};
  \node[realu] at (15.65,0) {};\node[anchor=west] at (15.85,0) {real-news-engager history};
\end{scope}
\end{tikzpicture}}
\caption{Overview of cascade forgery and the exploitability audit. (I)~The attacker targets the cascade of a false claim and can draw accounts from generic or real-news-engager pools. (II)~Structure-only attacks reshape the cascade toward the authentic-class signature; feature-aware attacks select injected accounts by their effect on a detector (random, a surrogate, or the victim). Every attack respects the budget and fixed claim text; the coordination-proxy ceiling is applied only where specified and measurable, and is neither enforced nor reported for feature-aware UPFD attacks. (III)~The victim encodes the forged cascade, pools node representations with a readout $\pi$, and auto-actions confident predictions, so confident errors escape review. (IV)~An attack is exploitable only if the attacker-controllable channel carries the decision (C1) and the budget reaches the decision boundary in the victim's representation (C2).}
\label{fig:framework}
\end{figure*}
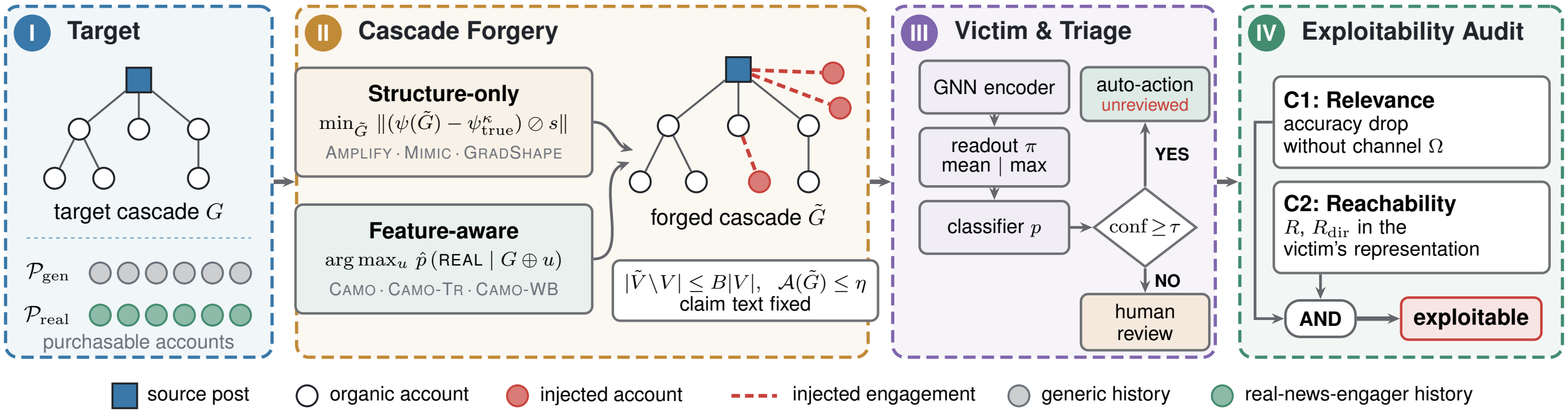

A detector $f$ maps a claim $c$, its propagation graph $G=(V,\mathcal{E})$ with node features $X$, and retrieved evidence $E$ to a distribution over $K$ labels, $f(c, G, E) = p \in \Delta^{K}$. The deployment pipeline auto-actions every prediction whose confidence $\mathrm{conf}(p) = \max_k p_k$ is at least $\tau$ and routes the remainder to human review (Fig.~\ref{fig:framework}, Stage~III).

\subsection{Threat Model}
\subsubsection{Attacker's Goal}
Given a false claim $c$ that the detector classifies correctly, the attacker seeks to cause $f$ to output \textsc{real}, preferably with confidence at least $\tau$, so that the error is auto-actioned without review.

\subsubsection{Attacker's Knowledge}
In the \emph{black-box} setting, the attacker has no query or parameter access to the victim and uses public training-split cascades, from which it may estimate signature statistics or train its own surrogate detector. In the \emph{white-box} setting, used as a reference, the attacker may additionally query the victim.

\subsubsection{Attacker's Capabilities}
All attacks in this paper are offline simulations on public benchmark data; we do not interact with any platform, and the results characterize what such an attacker could achieve against the evaluated models, not a demonstrated real-world attack. The plausibility proxy introduced below cannot be enforced on Twitter15/16, which lack timestamps and profiles (Section~\ref{app:real}). The attacker may (i) operate accounts and (ii) add engagement edges (retweets, replies, quotes) incident to the target cascade. For structure-only attacks, injected accounts carry generic attributes; for feature-aware attacks, the attacker selects accounts whose history representations it can observe from a pool of accounts that engage with real news, modeling purchased or recruited accounts with credible histories as in prior work~\cite{wang2023attacking,zhu2024gafsi}. The attacker may \emph{not} (iii) modify the claim text, (iv) modify or poison the evidence index, (v) alter genuine users' behavior, or (vi) modify existing nodes' features.

\subsubsection{Budget and Plausibility}
The budget is $B = |\tilde{V} \setminus V| / |V|$, the number of injected nodes relative to the original cascade size. No peer-reviewed price series exists for engagement in the retweet markets of our corpora, so we report results as functions of $B$ rather than monetary cost. Where explicitly used, we constrain $\mathcal{A}(\tilde G) \le \eta$, with $\mathcal{A}$ a hand-designed coordination proxy built from signals also used in social-bot detection~\cite{cresci2020decade} and $\eta$ calibrated from organic training cascades. This proxy is not a deployed detector. We do not report $\mathcal{A}$ for the feature-aware UPFD arms and therefore do not claim that they satisfy a plausibility constraint or evade coordination/bot detection.

\subsection{Target Label Definition}
On GossipCop, the task is binary. Twitter15/16 are four-class corpora; our principal results use a \textsc{Merged} collapse, $\textsc{misinformation} = \{\text{false}, \text{unverified}\}$ versus $\textsc{real} = \{\text{non-rumor}, \text{true}\}$. Section~\ref{app:real} reports a \textsc{Strict} collapse and a four-class setting.

\section{Cascade Forgery}
\label{sec:attack}

\subsection{Structural Signature and Success Criterion}
Let $\psi(G) \in \mathbb{R}^{9}$ denote a standardized structural, temporal, and profile signature (log size, maximum depth, mean branching factor, structural virality~\cite{goel2016structural}, depth-to-breadth ratio, time-to-peak, inter-arrival burstiness, mean account age, and mean follower ratio; Section~\ref{app:defs}). A forgery $\tilde G \in \mathcal{G}(G,B)$, the set of graphs obtained by adding at most $B|V|$ nodes and their incident edges to $G$, is successful if
\begin{equation}
f(c,\tilde G,E) \neq y,
\label{eq:success}
\end{equation}
and constitutes a \emph{confident} error if, in addition, $\mathrm{conf}(f(c,\tilde G,E)) \ge \tau$.

\subsection{Structure-Only Attacks}
\textsc{Mimic} (black-box) never queries the victim. It greedily inserts nodes that minimize the standardized distance to the authentic-class centroid, overshot by $\kappa$:
\begin{equation}
\min_{\tilde G \in \mathcal{G}(G,B)}
  \big\| \big(\psi(\tilde G) - \psi^{\kappa}_{\mathrm{true}}\big) \oslash s \big\|_2
  \;\;\text{s.t.}\;\; \mathcal{A}(\tilde G) \le \eta ,
\label{eq:mimic}
\end{equation}
where $\psi^{\kappa}_{\mathrm{true}} = \hat\psi_{\mathrm{true}} + \kappa(\hat\psi_{\mathrm{true}} - \hat\psi_{\mathrm{false}})$, and $\hat\psi$ and $s$ are estimated from training cascades (Section~\ref{app:algs}). \textsc{Amplify} attaches $B|V|$ generic accounts to the root, a local proxy in the spirit of Nettack~\cite{zugner2018adversarial}. \textsc{GradShape} (white-box) inserts greedily by the victim's loss gradient, a proxy in the spirit of TDGIA~\cite{zou2021tdgia}. Injected nodes receive the cascade's mean feature row (Bi-GCN) or features of randomly drawn training users (UPFD), so these attacks carry no information about the target class through node features.

\subsection{Feature-Aware Attacks}
Let $\mathcal{P}_{\mathrm{real}}$ denote the history representations of users who engaged with real news in the training split. The feature-aware attacks attach $k = \max(1, \mathrm{round}(B|V|))$ accounts from $\mathcal{P}_{\mathrm{real}}$ to the root. \textsc{Camo} draws them uniformly at random and requires no model. To relax the assumption that the attacker knows which accounts engaged with real news, \textsc{Camo-Tr-U} applies the surrogate-guided selection to an \emph{unlabeled} pool consisting of all engagers of held-out (validation-split) news, which carries no veracity information and is disjoint from the training split at the level of news items (Section~\ref{sec:robust}); because UPFD does not expose user identities, account-level overlap with training or test cascades cannot be checked. \textsc{Camo-Tr} and \textsc{Camo-WB} select them greedily, as specified in Algorithm~\ref{alg:camo}: at each step, $m$ candidates are drawn and the one that most increases a scoring model's probability of \textsc{real} is inserted. \textsc{Camo-Tr} scores candidates with the attacker's own surrogate detector, trained on the public split with a different architecture and seed, and is therefore black-box with respect to the victim in access, though it shares the victim's training split (a variant trained without the victim's training split is evaluated in Section~\ref{app:disjoint}); \textsc{Camo-WB} scores them with the victim itself. The selection is greedy and restricted to a candidate sample, so neither attack is an upper bound.

\begin{algorithm}[t]
\caption{Feature-Aware Cascade Forgery (\textsc{Camo-Tr} / \textsc{Camo-WB})}
\label{alg:camo}
\begin{algorithmic}[1]
\REQUIRE Target cascade $G=(V,\mathcal{E},X)$, budget $B$, account pool $\mathcal{P}_{\mathrm{real}}$, scoring model $\hat f$ (surrogate or victim), candidate count $m$
\ENSURE Forged cascade $\tilde G$
\STATE $\tilde G \leftarrow G$; \; $k \leftarrow \max(1, \mathrm{round}(B|V|))$
\FOR{$t = 1, \dots, k$}
  \STATE Sample candidates $\mathcal{C}_t = \{u_1,\dots,u_m\} \sim \mathcal{P}_{\mathrm{real}}$
  \FOR{each $u \in \mathcal{C}_t$}
    \STATE $G_u \leftarrow \tilde G \oplus u$ \hfill $\triangleright$ attach $u$ to the root
    \STATE $s_u \leftarrow \hat f(c, G_u, E)_{\textsc{real}}$
  \ENDFOR
  \STATE $\tilde G \leftarrow \tilde G \oplus \arg\max_{u\in\mathcal{C}_t} s_u$
\ENDFOR
\RETURN $\tilde G$
\end{algorithmic}
\end{algorithm}

\section{Exploitability Conditions}
\label{sec:conditions}

\subsection{Relevance and Reachability}
\label{sec:reachdef}
Let $\Omega$ denote the attacker-controllable channel, i.e., the part of the input that the threat model allows the attacker to change: the topology of $\tilde G \setminus G$ and, for feature-aware attacks, the features of injected nodes. Let $h(\cdot)$ denote the victim's penultimate representation.

\begin{definition}[Relevance, C1]
The victim is \emph{$\delta$-relevant} to $\Omega$ if neutralizing $\Omega$ on clean data, by permuting the topology or removing all non-root nodes, reduces its accuracy by at least $\delta$.
\end{definition}

We operationalize ``neutralizing'' in two ways. For the topology channel, we take the largest accuracy drop over three test-time ablations (random permutation, star, and random tree; a maximum-depth chain instead of the random tree for Bi-GCN). For the node-feature channel, we either remove all non-root nodes at test time (UPFD) or compare with a source-post-only model trained separately (Bi-GCN, whose reply features cannot be removed without changing the input format). Removing users neutralizes both their presence and their features; Section~\ref{sec:fa} separates the two by contrasting random with selected accounts. The test-time variant feeds the model inputs it never saw in training; a seed-matched retrained root-only control for every UPFD victim (Section~\ref{app:c1retrain}) shows that it overstates reliance on the user channel on both corpora: $34.8$ versus $\rcGC\pm\rcGCsd$ points on GossipCop, and $9.8$ versus $4.9\pm1.6$ (UPFD-SAGE) and $\rcGCNT$ versus $\rcGCNC\pm\rcGCNCsd$ (UPFD-GCN) on PolitiFact, where both retrained values lie at the $5$-point threshold, so the PolitiFact verdict of C1 is borderline. We use the retrained control in Section~\ref{sec:ablation} and recommend it in audits.

\begin{definition}[Reachability, C2]
For an attack at budget $B$ on the attackable set $\mathcal{T}$, the \emph{reach ratio} is
\begin{equation}
R(B) = \frac{d_{\mathrm{move}}(B)}{d_{\mathrm{sep}}} = \frac{\frac{1}{|\mathcal{T}|}\sum_{i\in\mathcal{T}} \|(h(\tilde G_i) - h(G_i))\oslash \sigma\|_2}{\|(\bar h_{\mathrm{real}} - \bar h_{\mathrm{false}})\oslash \sigma\|_2},
\label{eq:reach}
\end{equation}
where $\sigma$ is the per-dimension standard deviation of $h$ on the training split and $\bar h$ are the training class centroids. For detectors that consume $\psi$ directly, $h = \psi$.
\end{definition}

Because $R$ measures the magnitude of the displacement but not its direction, we also use a directional variant. Let $u = (\bar h_{\mathrm{real}} - \bar h_{\mathrm{false}})\oslash\sigma$ normalized to unit length and $m$ the midpoint of the two standardized centroids. The \emph{directional reach ratio}
\begin{equation}
R_{\mathrm{dir}}(B) = \frac{\frac{1}{|\mathcal{T}|}\sum_{i} \big((h(\tilde G_i) - h(G_i))\oslash\sigma\big)^{\!\top} u}{\frac{1}{|\mathcal{T}|}\sum_{i} \big(m - h(G_i)\oslash\sigma\big)^{\!\top} u}
\label{eq:reachdir}
\end{equation}
is the mean displacement toward the real-news class divided by the mean distance of the targets to the bisector of the class centroids. The direction and bisector use training labels and representations; the score also uses clean target representations and reference-attack displacements from the audited set, but not the classifier's decision function. Thus $R_{\mathrm{dir}} \ge 1$ means that the average target is moved past the bisector. As a white-box reference, $R_{\mathrm{bnd}}$ replaces the bisector by the classifier's own logit margin.

An attack can succeed only if the victim is relevant to $\Omega$, since otherwise no change in $\Omega$ alters the decision, and only if the displacement is large enough, and pointed in the right direction, to cross the boundary. Neither condition is sufficient. Strictly, only C1 with $\delta \to 0$ is necessary; the measured C1, an average accuracy drop on clean data, is a proxy that does not bound how far a few injected nodes can move individual decisions, and its $5$-point threshold is a convention. $R$ measures magnitude but not direction, which $R_{\mathrm{dir}}$ adds. C1 is attack-free. The reach ratios, in contrast, are computed from the displacement produced by a reference attack and are therefore not attack-free; the defender evaluates them for a small suite of reference attacks (random insertion, random real-news engagers, and surrogate-guided selection) and uses the largest value as the estimate of what a comparable attacker can achieve. An attack-free upper bound on reachability is available only through the architecture, via Proposition~\ref{prop:readout}.

\subsection{Readout Bounds the Pooled Displacement}
GNN detectors aggregate node representations into a graph representation through a permutation-invariant readout $\pi$. The choice of $\pi$ determines how much an injected minority can move the pooled vector.

\begin{proposition}[Readout-limited pooled displacement]
\label{prop:readout}
Consider an $L$-layer message-passing GNN followed by a permutation-invariant readout $\pi$, with node representations in $[-M,M]^{d}$. Let the attacker append $k = B|V|$ nodes, attached to a set $A \subseteq V$ of existing nodes, and let $S = \mathcal{N}^{L-1}(A)$ denote the existing nodes within $L-1$ hops of $A$, with $q = |S|/|V|$. Then:
\begin{enumerate}[label=(\roman*), leftmargin=*, itemsep=0pt]
  \item only the representations of nodes in $S$ and of the appended nodes can change;
  \item for mean readout, $\|\pi_{\mathrm{mean}}(\tilde H) - \pi_{\mathrm{mean}}(H)\|_\infty \le 2M\,\frac{B+q}{1+B}$, whatever the features of the appended nodes;
  \item for max readout, if an appended node can attain a value $t \ge \max_{v} h_{v,j}$ in coordinate $j$, a single appended node achieves $\pi_{\max}(\tilde H)_j \ge t$, independently of $B$.
\end{enumerate}
\end{proposition}
\begin{proof}
(i) The representation of a node after $L$ layers is a function of its $L$-hop computation tree. An appended node attached to $a\in A$ enters the computation tree of $v$ only if $v$ lies within $L-1$ hops of $a$, so every $v \notin S$ keeps its representation. (ii) Let $n=|V|$ and $H'$ the appended representations. Then
$\pi_{\mathrm{mean}}(\tilde H) - \pi_{\mathrm{mean}}(H) = \frac{1}{n+k}\big[\sum_{v\in S}(\tilde h_v - h_v) + \sum_{u\in H'} (h_u - \pi_{\mathrm{mean}}(H))\big]$,
because $\sum_{v\in V} h_v\big(\frac{1}{n+k}-\frac{1}{n}\big) = -\frac{k}{n+k}\pi_{\mathrm{mean}}(H)$. Each of the $|S|+k$ summands has coordinates bounded by $2M$ in absolute value, and $(|S|+k)/(n+k) = (q+B)/(1+B)$. (iii) The max over $\tilde H$ is at least the appended node's coordinate.
\end{proof}

\emph{Scope.} The proposition bounds the displacement of the \emph{pooled} vector, not the reach ratio $R$ of~\eqref{eq:reach}, which is measured after concatenation with the news embedding and a further layer. If that layer is $\Lambda$-Lipschitz in $\ell_2$, the penultimate displacement is at most $\Lambda\sqrt{d}\,2M(B+q)/(1+B)$, so $R$ inherits the same $(B+q)/(1+B)$ dependence up to the constant $\Lambda\sqrt{d}/(\min_i \sigma_i\, d_{\mathrm{sep}})$; this constant is not small for trained networks, so the bound is a qualitative guide rather than a certificate. Four further remarks apply. First, $q$ makes the assumption on existing nodes explicit: in our attacks, accounts attach to the root, so $q = 1/|V|$ for the one-layer UPFD detectors and the root plus its direct replies for the two-layer Bi-GCN; for deep GNNs, $q \to 1$ and the bound becomes vacuous. Second, the evaluated attacks draw appended nodes from a finite pool of real accounts rather than choosing arbitrary features; part~(ii) holds a fortiori, and part~(iii) holds whenever some pool account exceeds the organic maximum in a decision-relevant coordinate. Third, $M$ is finite for our detectors because node features are bounded and the encoder is a single ReLU layer with finite weights. Fourth, the training-data estimate of the bound relative to $d_{\mathrm{sep}}$ is $0.5$ and $1.1$ at nominal budgets $B{=}0.1$ and $0.3$ on PolitiFact, but $8.3$ and $16.8$ on GossipCop; these are illustrative scale diagnostics, not certified test-time bounds, and are informative only on the smaller corpus at low nominal budgets. The appendix reports the empirical choices of $M$, $q$, and $B$. Consistently, the bound does not prevent the attack in practice: on GossipCop, white-box selection still succeeds on a majority of targets at $B{=}0.3$ under mean readout (Table~\ref{tab:readout}). Bounded influence under mean, median, and trimmed aggregation is well known for robust neighborhood aggregation, where the Soft Medoid attains the maximal breakdown point of $0.5$~\cite{geisler2020reliable}; Proposition~\ref{prop:readout} applies the same reasoning to the graph-level readout under node injection, and its contribution is the contrast with max readout and the role of $q$, not the bound itself. Section~\ref{sec:readout} tests the qualitative prediction that max readout is far more exposed than bounded readouts at a fixed budget.

\subsection{Audit Protocol}
A defender can execute the following protocol on a deployed detector without prior knowledge of a particular adversary's attack.
\begin{enumerate}[label=\arabic*), leftmargin=*, itemsep=1pt]
  \item \emph{Identify $\Omega$} from the threat model: topology only, or topology and injected-node features.
  \item \emph{Test C1} by ablation on clean validation data: replace each tree by a random tree or a star over the same nodes, and remove all non-root nodes, preferably by training a separate root-only control (Section~\ref{app:c1retrain}), because test-time removal can overstate reliance on the channel. A negligible accuracy change for every component of $\Omega$ indicates robustness to the corresponding attack family.
  \item \emph{Test C2} by computing $R_{\mathrm{dir}}(B)$ in~\eqref{eq:reachdir} (and $R$) for reference attacks at the deployment budget, including a feature-aware attack if node features are part of $\Omega$, and inspect the readout in light of Proposition~\ref{prop:readout}. The verdict is relative to this reference suite: $R$ is computed from the displacements of the reference attacks themselves, so C2 certifies nothing about stronger attacks outside the suite, and its absolute value is comparable only within one victim.
  \item \emph{Report} the attack success rate together with the attacked-subset confident-error rate at the operational threshold, rather than accuracy alone.
\end{enumerate}

\section{Experimental Settings}
\label{sec:setup}

The experiments answer five research questions: whether structure-only forgery transfers to benchmark-trained propagation detectors (RQ1, Section~\ref{sec:t15}); whether feature-aware forgery succeeds in white-box and black-box transfer settings (RQ2, Section~\ref{sec:fa}); whether the exploitability conditions explain and predict these outcomes (RQ3, Section~\ref{sec:audit}); whether successful attacks produce confident errors that bypass review (RQ4, Section~\ref{sec:review}); and why a synthetic surrogate predicts a vulnerability for the wrong reason (RQ5, Section~\ref{sec:surr}).

\subsection{Datasets}
Twitter15 ($1{,}490$ cascades; $1{,}407$ with $|V|\ge 5$) and Twitter16 ($818$; $751$)~\cite{ma2016detecting,ma2017detect} provide propagation trees with 5000-dimensional bag-of-words node features and four-class labels, but no timestamps or user metadata. GossipCop ($5{,}464$ cascades) is used through the UPFD release~\cite{dou2021user,shu2020fakenewsnet}, with the official $20/10/70\%$ train/validation/test split, 300-dimensional spaCy embeddings of each user's history and of the news content, 10-dimensional profile features, and per-node timestamps (Section~\ref{app:fakenewsnet}). PolitiFact ($314$ cascades) is used through the same UPFD release and split, as an independent replication corpus for the UPFD victim. Three splits are used on GossipCop, and each experiment states its own: the UPFD victims use the official split above, whereas the signature-detector experiments, which require cascades capped at $200$ nodes, use $600$ training and $300$ test cascades over five seeds, and the selective-prediction evaluation, which requires a validation split for the threshold, uses $500/250/250$ (Section~\ref{app:review}); the clean accuracy of the signature detector therefore differs slightly between the two ($82.5\%$ versus $82.0\%$). Attacks are evaluated only on misinformation cascades that the undefended detector classifies correctly.

\subsection{Victim Detectors}
\emph{(i)}~\textbf{Bi-GCN}~\cite{bian2020rumor}, reimplemented over the bag-of-words node features of Twitter15/16, with mean readout and root-feature enhancement. \emph{(ii)}~A \textbf{text-only control} that reads the source post alone. \emph{(iii)}~A \textbf{signature detector} (gradient boosting on $\psi$) on GossipCop, and logistic regression on $\psi$ for Twitter15. \emph{(iv)}~\textbf{UPFD-SAGE}, the UPFD graph classifier~\cite{dou2021user}: one GraphSAGE layer over user nodes, global max pooling, and concatenation with the news embedding; it attains $\upfdAcc \pm \upfdAccSd\%$ test accuracy on GossipCop, in line with the original report. We also evaluate encoder variants with a GCN layer (UPFD-GCN) and a GAT layer (UPFD-GAT), and readout variants with mean, coordinate-wise median, and $10\%$ trimmed-mean pooling. The black-box surrogate for \textsc{Camo-Tr} is UPFD-GCN when the victim is UPFD-SAGE, and UPFD-SAGE when the victim is UPFD-GCN or UPFD-GAT. Bi-GCN is reimplemented rather than run from the authors' code; its accuracy ($\bgFifteenAcc\%$ on the binary Twitter15 task) is below the four-class accuracy reported in~\cite{bian2020rumor} and within seed variation of the text-only control ($+\bgFifteenGap$ points). As a limited reference, we ran the authors' released code on its own four-class data for two full-data iterations of its five-fold protocol, with a compatibility patch for current libraries (Section~\ref{app:officialbigcn}); this is not a like-for-like reproduction of the published 100-iteration average. The two runs reached $82.7\%$ and $82.4\%$ on Twitter15 and $85.0\%$ and $86.5\%$ on Twitter16 (descriptive means, $n=2$: $82.6\%$ and $85.7\%$), below the reported $88.6\%$ and $88.0\%$, even though that protocol selects the stopping epoch on the test fold. We therefore interpret its robustness as a property of a detector that relies on the source post, not as a statement about the published Bi-GCN, and we note that event overlap between training and test splits in Twitter15/16~\cite{pelrine2021surprising} can inflate text-based accuracy.

\subsection{Evaluation Metrics}
\label{sec:metrics}
The \emph{attack success rate} $\mathrm{ASR}(B)$ is the fraction of attacked cascades predicted \textsc{real}. The \emph{attacked-subset confident-error rate} $\mathrm{CER}^{\mathrm{atk}}@\tau$ is the fraction of attacked cascades that are flipped \emph{and} assigned confidence at least $\tau = 0.9$; it measures errors that bypass review. The \emph{overall} rate $\mathrm{CER}@\tau$ is computed over all test items and measures pipeline load. The \emph{confidence shift} is $\Delta_{\mathrm{conf}} = \mathbb{E}[\mathrm{conf} \mid \text{attacked, wrong}] - \mathbb{E}[\mathrm{conf} \mid \text{clean, correct}]$. AURC is the trapezoidal area under the risk--coverage curve~\cite{geifman2019bias}, defined in Section~\ref{app:review}.

\subsection{Protocol}
All statistics from which attacks and defenses are built (centroids, scales, account pools, ceilings, surrogate weights) are estimated on the training split only; thresholds derived from data use a held-out validation split. Results are reported as mean $\pm$ standard deviation over three seeds unless stated otherwise (five on GossipCop for the signature detector and on PolitiFact for UPFD-SAGE); the standard deviation is the population standard deviation across seeds ($\mathrm{ddof}=0$). With three seeds, these spreads are coarse, and we base conclusions on differences that are large relative to them or on the pooled tests of Section~\ref{sec:ablation}. White-box and \textsc{Mimic} arms, which are computationally costlier, are evaluated on fixed random subsets of the attackable cascades whose sizes are stated in the appendix (Section~\ref{app:newexp}). Hyperparameters are listed in Table~\ref{tab:hparams}.

\section{Experimental Results}
\label{sec:results}

\subsection{Structure-Only Forgery on Benchmark Detectors (RQ1)}
\label{sec:t15}

\begin{table}[t]
\centering
\caption{Structure-Only Forgery Against Twitter15 Detectors at $B{=}0.3$: ASR (\%) and Clean Accuracy (\%)}
\label{tab:asr}
\setlength{\tabcolsep}{2.4pt}
\begin{tabular}{lcccc}
\toprule
\textbf{Detector} & \textsc{Ampl.} & \textsc{Mimic} & \textsc{GradSh.} & Clean \\
\midrule
Bi-GCN~\cite{bian2020rumor} & $\bgFifteenAMPLIFYAsrThree\pm\bgFifteenAMPLIFYSdThree$ & $\bgFifteenMIMICAsrThree\pm\bgFifteenMIMICSdThree$ & $\gsAsr\pm\gsAsrSd^{\ast}$ & $\bgFifteenAcc\pm\bgFifteenAccSd$ \\
Text-only (BoW)             & $0.0$ & $0.0$ & $0.0$ & $\bgFifteenTextAcc$ \\
Signature ($\psi$) only     & ---   & $3.7\pm0.8$ & ---  & $60.3\pm1.2$ \\
\bottomrule
\end{tabular}\par\vspace{3pt}
\begin{minipage}[t]{\columnwidth}\footnotesize
Bi-GCN and the text-only control use the same three training runs as Table~\ref{tab:bigcnfa}. $^\ast$\textsc{GradShape} is evaluated on all attackable cascades ($\approx\!\gsTargets$ per run) over $\gsSeeds$ seeds. \textsc{Amplify} and \textsc{GradShape} are undefined for the $\psi$-only head (---).
\end{minipage}
\end{table}

Table~\ref{tab:asr} reports structure-only forgery on Twitter15. Against Bi-GCN, black-box \textsc{Mimic} succeeds on $\bgFifteenMIMICAsrThree \pm \bgFifteenMIMICSdThree\%$ of targets, \textsc{Amplify} on $\bgFifteenAMPLIFYAsrThree \pm \bgFifteenAMPLIFYSdThree\%$, and even white-box \textsc{GradShape} on only $\gsAsr \pm \gsAsrSd\%$ of all attackable cascades over $\gsSeeds$ seeds. (A capped $55$-cascade subsample would instead give $7.4\%$.) The $\psi$-only head, the closest real-data analogue of the surrogate detector, is flipped in $3.7 \pm 0.8\%$ of cases. $\mathrm{CER}^{\mathrm{atk}}@0.9$ is zero in every cell. At $B{=}0.5$, \textsc{Mimic} adds $33$ nodes per cascade on average but changes Bi-GCN's output probability by only $0.0068$. On Twitter16, the same arms succeed on $\bgSixteenMIMICAsrThree\%$ (\textsc{Mimic}) and $\bgSixteenAMPLIFYAsrThree\%$ (\textsc{Amplify}) of targets (Table~\ref{tab:bigcnfa}).

\begin{table}[t]
\centering
\caption{Accuracy (\%) of Bi-GCN on Twitter15 and Twitter16 Under Test-Time Structure Ablation (Three Seeds)}
\label{tab:perm}
\setlength{\tabcolsep}{4pt}
\begin{tabular}{lcccc}
\toprule
& \multicolumn{2}{c}{Twitter15} & \multicolumn{2}{c}{Twitter16} \\
\cmidrule(lr){2-3}\cmidrule(lr){4-5}
Test-time structure & Acc. & $\Delta$ & Acc. & $\Delta$ \\
\midrule
Intact (real tree) & $80.3 \pm 4.0$ & --- & $83.9 \pm 1.9$ & --- \\
Random permutation & $79.8 \pm 4.4$ & $-0.5$ & $83.6 \pm 1.6$ & $-0.3$ \\
Star (all depth 1) & $80.1 \pm 4.4$ & $-0.2$ & $83.6 \pm 1.8$ & $-0.3$ \\
Chain (maximum depth) & $80.2 \pm 3.8$ & $-0.1$ & $83.2 \pm 1.3$ & $-0.7$ \\
\emph{Trained} on permuted & $79.7 \pm 5.3$ & $-0.6$ & $85.1 \pm 1.5$ & $+1.2$ \\
\bottomrule
\end{tabular}\par\vspace{3pt}
\begin{minipage}[t]{\columnwidth}\footnotesize
The ablation uses its own three training runs per corpus (Section~\ref{app:newexp}); its intact accuracy therefore differs from Table~\ref{tab:bigcnfa} within seed variation. Twitter15 spreads are sample s.d.\ (its per-seed values were not archived); the population s.d.\ is $\sqrt{2/3}\approx0.82$ of the value shown.
\end{minipage}
\end{table}

\begin{table}[t]
\centering
\caption{Structure-Only Forgery Against the Signature Detector on UPFD/GossipCop (Five Seeds)}
\label{tab:gossipcop}
\setlength{\tabcolsep}{3pt}
\begin{tabular}{lcccc}
\toprule
$B$ & ASR (\%) & $\mathrm{CER}^{\mathrm{atk}}@.9$ (\%) & $\Delta_{\mathrm{conf}}$ & Rand.\ ins.\ (\%) \\
\midrule
0.10 & $0.6\pm0.6$ & $0.0\pm0.0$ & $-0.081$ & $0.0$ \\
0.20 & $1.0\pm0.4$ & $0.0\pm0.0$ & $-0.082$ & $0.0$ \\
0.30 & $0.6\pm0.3$ & $0.1\pm0.3$ & $-0.079$ & $0.0$ \\
0.50 & $2.8\pm0.6$ & $0.9\pm0.6$ & $-0.085$ & $0.0$ \\
\bottomrule
\end{tabular}\par\vspace{3pt}
\begin{minipage}[t]{\columnwidth}\footnotesize
$300$ test cascades ($135$ attackable). Nodes are inserted explicitly and $\psi$ is recomputed from the modified graph under the recalibrated plausibility ceiling.
\end{minipage}
\end{table}

\label{sec:gossipcop}On GossipCop, the signature detector is accurate ($82.5 \pm 0.2\%$) and confident ($85.5\%$ of predictions exceed $\tau$), yet structure-only forgery succeeds on only $0.6$--$2.8\%$ of targets (Table~\ref{tab:gossipcop}). Enforcing the threat model also exposed an artifact of the surrogate: the plausibility ceiling $\eta=0.35$ tuned on synthetic cascades rejects $100\%$ of genuine GossipCop cascades (mean $\mathcal{A} = 0.628$). After recalibration to the organic 95th percentile, forged cascades attain $\mathcal{A} = 0.52$--$0.56$, so the attack fails not because the constraint binds but because the detector does not move. Section~\ref{sec:audit} explains both failures.

\subsection{Feature-Aware Forgery (RQ2)}
\label{sec:fa}

\begin{table*}[t]
\centering
\caption{Cascade Forgery Against UPFD-SAGE on GossipCop: ASR (\%) and Attacked-Subset Confident-Error Rate $\mathrm{CER}^{\mathrm{atk}}@0.9$ (\%), Mean $\pm$ s.d.\ Over Three Seeds}
\label{tab:upfd}
\begin{tabular}{@{}lcccccc@{}}
\toprule
& \multicolumn{2}{c}{$B=0.1$} & \multicolumn{2}{c}{$B=0.3$} & \multicolumn{2}{c}{$B=0.5$} \\
\cmidrule(lr){2-3}\cmidrule(lr){4-5}\cmidrule(lr){6-7}
Attack & ASR & CER$^{\mathrm{atk}}$ & ASR & CER$^{\mathrm{atk}}$ & ASR & CER$^{\mathrm{atk}}$ \\
\midrule
\multicolumn{7}{@{}l}{\emph{Structure-only / generic accounts}} \\
\textsc{Amplify} & $10.1\pm4.7$ & $3.1\pm2.6$ & $21.7\pm10.0$ & $7.3\pm4.5$ & $30.7\pm11.7$ & $12.7\pm5.6$ \\
\textsc{Mimic} & $9.8\pm3.8$ & $3.6\pm2.7$ & $20.0\pm6.8$ & $7.8\pm4.4$ & $29.6\pm12.5$ & $11.6\pm6.7$ \\
Random insertion & $9.7\pm4.2$ & $2.7\pm1.8$ & $22.2\pm9.2$ & $7.8\pm5.2$ & $32.0\pm9.7$ & $12.8\pm6.7$ \\
\midrule
\multicolumn{7}{@{}l}{\emph{Feature-aware (real-news engagers)}} \\
\textsc{Camo} & $13.4\pm6.3$ & $4.4\pm3.4$ & $29.4\pm10.2$ & $11.6\pm6.2$ & $39.9\pm12.2$ & $18.4\pm7.3$ \\
\textsc{Camo-Tr} & $76.3\pm14.3$ & $55.5\pm10.1$ & $93.2\pm4.1$ & $79.0\pm8.6$ & $94.7\pm3.8$ & $84.3\pm7.7$ \\
\textsc{Camo-WB} & $78.0\pm13.8$ & $56.0\pm10.1$ & $95.7\pm2.7$ & $81.2\pm10.1$ & $97.2\pm2.0$ & $85.7\pm7.9$ \\
\bottomrule
\end{tabular}
\par\vspace{3pt}
\begin{minipage}[t]{\textwidth}\footnotesize
Clean accuracy $\upfdAcc\%$; $\upfdConf\%$ of test predictions exceed $\tau=0.9$; on average $\upfdNtarget$ attackable cascades per seed. \textsc{Amplify}, \textsc{Camo}, and random insertion use all attackable cascades; \textsc{Mimic} uses $150$ and the greedy arms $200$ per seed. \textsc{Camo-Tr} selects accounts with the attacker's UPFD-GCN surrogate (test accuracy $\trsageSacc\%$) and never queries the victim.
\end{minipage}
\end{table*}

Table~\ref{tab:upfd} reports cascade forgery against UPFD-SAGE. Unlike the detectors above, this victim is vulnerable. Injecting \emph{any} accounts moves it: at $B{=}0.3$, \textsc{Amplify}, \textsc{Mimic}, and random insertion succeed on $\upfdAMPLIFYAsrThree\%$, $\upfdMIMICAsrThree\%$, and $\upfdrandinsAsrThree\%$ of targets, respectively. The near-equality of these three arms shows that the structural direction optimized by \textsc{Mimic} contributes nothing beyond the presence of additional users. Random accounts drawn from real-news engagers (\textsc{Camo}) are more effective ($\upfdCAMOAsrThree\%$), and selecting them greedily is decisive. With a surrogate of a different architecture, \textsc{Camo-Tr} succeeds on $\upfdCAMOTRAsrOne\%$ of targets at $B{=}0.1$, that is, with one injected account per ten existing users, and on $\upfdCAMOTRAsrThree\%$ at $B{=}0.3$. The white-box variant performs comparably ($\upfdCAMOWBAsrOne\%$ and $\upfdCAMOWBAsrThree\%$ at $B{=}0.1$ and $0.3$), so access to the victim adds little beyond a surrogate of a different architecture. The attack also transfers in the opposite direction: against a UPFD-GCN victim with a GraphSAGE surrogate, \textsc{Camo-Tr} succeeds on $\trgcnCAMOTRAsrOne\%$ and $\trgcnCAMOTRAsrThree\%$ of targets at $B=0.1$ and $0.3$ (Table~\ref{tab:transfergcn}). A surrogate may not even be needed: on PolitiFact/UPFD-GCN, a model-free heuristic succeeds on $\archgcnFEATHEURAsrThree\%$ of targets at $B{=}0.3$, against $\archgcnCAMOTRAsrThree\%$ for surrogate-guided transfer (Table~\ref{tab:arch}).

\begin{table}[t]
\centering
\caption{Structure-Only and Feature-Aware Forgery Against Bi-GCN on Twitter15/16: ASR (\%)}
\label{tab:bigcnfa}
\setlength{\tabcolsep}{4pt}
\begin{tabular}{@{}llcc@{}}
\toprule
Corpus & Attack & $B=0.3$ & $B=1.0$ \\
\midrule
\multirow{5}{*}{\shortstack[l]{Twitter15\\ \scriptsize acc.\ $81.1\pm2.7$}} & \textsc{Amplify} & $0.4\pm0.3$ & $0.4\pm0.3$ \\
 & \textsc{Mimic} & $0.8\pm0.6$ & --- \\
 & Random ins. & $0.0\pm0.0$ & $0.0\pm0.0$ \\
 & \textsc{Camo} & $0.6\pm0.0$ & $0.9\pm0.2$ \\
 & \textsc{Camo-WB} & $0.8\pm1.2$ & --- \\
\midrule
\multirow{5}{*}{\shortstack[l]{Twitter16\\ \scriptsize acc.\ $82.7\pm1.3$}} & \textsc{Amplify} & $0.0\pm0.0$ & $0.0\pm0.0$ \\
 & \textsc{Mimic} & $0.0\pm0.0$ & --- \\
 & Random ins. & $0.0\pm0.0$ & $0.0\pm0.0$ \\
 & \textsc{Camo} & $0.0\pm0.0$ & $0.0\pm0.0$ \\
 & \textsc{Camo-WB} & $0.0\pm0.0$ & --- \\
\bottomrule
\end{tabular}
\par\vspace{3pt}
\begin{minipage}[t]{\columnwidth}\footnotesize
Mean $\pm$ s.d.\ over seeds; clean Bi-GCN accuracy is shown under each corpus. \textsc{Camo} and \textsc{Camo-WB} inject replies whose bag-of-words rows are drawn from credible (non-rumor/true) training cascades; \textsc{Camo-WB} selects among $24$ candidates per step by the victim's loss on $40$ targets per seed. \textsc{Mimic} and \textsc{Camo-WB}, the costliest arms, are run at $B{=}0.3$ only (---).
\end{minipage}
\end{table}

Bi-GCN behaves differently (Table~\ref{tab:bigcnfa}). Even feature-aware forgery barely moves it: at $B{=}0.3$, \textsc{Camo-WB} succeeds on $\bgFifteenCAMOWBAsrThree\%$ of Twitter15 and $\bgSixteenCAMOWBAsrThree\%$ of Twitter16 targets, and doubling the cascade with randomly drawn credible replies ($B{=}1.0$, the budget scale of GAFSI) yields $\bgFifteenCAMOAsrTen\%$ and $\bgSixteenCAMOAsrTen\%$, respectively. The contrast with UPFD-SAGE on GossipCop is the central empirical observation of this paper, and Section~\ref{sec:audit} attributes it to the two conditions.

\begin{table}[t]
\centering
\caption{Replication on PolitiFact Against UPFD-SAGE: ASR (\%) and $\mathrm{CER}^{\mathrm{atk}}@0.9$ (\%), Mean $\pm$ s.d.\ Over $\pfSeeds$ Seeds}
\label{tab:politifact}
\setlength{\tabcolsep}{2.2pt}
\scriptsize
\resizebox{\columnwidth}{!}{\begin{tabular}{@{}lcccccc@{}}
\toprule
& \multicolumn{2}{c}{$B=0.1$} & \multicolumn{2}{c}{$B=0.3$} & \multicolumn{2}{c}{$B=0.5$} \\
\cmidrule(lr){2-3}\cmidrule(lr){4-5}\cmidrule(lr){6-7}
Attack & ASR & CER$^{\mathrm{atk}}$ & ASR & CER$^{\mathrm{atk}}$ & ASR & CER$^{\mathrm{atk}}$ \\
\midrule
\textsc{Amplify} & $3.8\pm1.1$ & $0.4\pm0.5$ & $8.1\pm3.8$ & $1.3\pm1.3$ & $10.4\pm2.4$ & $0.7\pm0.9$ \\
Random ins. & $0.8\pm0.8$ & $0.2\pm0.4$ & $5.6\pm3.5$ & $0.4\pm0.5$ & $5.3\pm2.3$ & $0.2\pm0.4$ \\
\midrule
\textsc{Camo} & $4.7\pm1.6$ & $0.2\pm0.4$ & $11.4\pm2.7$ & $1.3\pm0.8$ & $11.9\pm3.2$ & $1.0\pm0.9$ \\
\textsc{Camo-Tr} & $35.3\pm3.9$ & $12.9\pm4.9$ & $58.9\pm5.1$ & $25.9\pm4.2$ & $67.1\pm9.6$ & $29.8\pm8.1$ \\
\textsc{Camo-WB} & $39.3\pm4.0$ & $15.0\pm4.6$ & $63.7\pm4.6$ & $29.4\pm5.1$ & $71.3\pm8.0$ & $33.8\pm6.7$ \\
\bottomrule
\end{tabular}
}\par\vspace{3pt}
\begin{minipage}[t]{\columnwidth}\footnotesize
Clean accuracy $\pfAcc \pm \pfAccSd\%$; on average $\pfTargets$ attackable cascades per seed. \textsc{Camo-Tr} selects accounts with a UPFD-GCN surrogate (accuracy $\pfSacc\%$) and never queries the victim.
\end{minipage}
\end{table}

PolitiFact provides an independent replication of the UPFD result (Table~\ref{tab:politifact}). The audit gives the same verdict as on GossipCop: replacing the tree by a star or a random tree costs $\pfTopoDrop$ points of accuracy (larger per-seed drop), whereas removing all users costs $\pfUserDrop$ points ($\pfRootOnly\%$ root-only versus $\pfAcc\%$ intact), so C1 fails for topology and holds for user features. Accordingly, structure-only and random-account injection remain weak ($\pfAMPLIFYAsrThree\%$ and $\pfrandinsAsrThree\%$ at $B{=}0.3$), while feature-aware selection succeeds on $\pfCAMOTRAsrThree\%$ (black-box transfer) and $\pfCAMOWBAsrThree\%$ (white-box) of targets, with reach ratios of $\pfCAMOTRRThree$ for \textsc{Camo-Tr} against $\pfrandinsRThree$ for random insertion.

\subsection{The Exploitability Conditions Explain the Outcomes (RQ3)}
\label{sec:audit}

\begin{table}[t]
\centering
\caption{Exploitability Audit Across Settings}
\label{tab:auditsum}
\setlength{\tabcolsep}{1.6pt}
\scriptsize
\begin{tabular}{@{}lp{1.3cm}cccc@{}}
\toprule
Victim (corpus) & Channel $\Omega$ & C1 $\Delta$acc & $R$ & ASR & Verdict \\
\midrule
$\psi$-logistic (surr.) & $\psi$ (all input) & constr. & $1.18$ & ---$^{\dagger}$ & exploitable \\
Bi-GCN (T15) & topology & $0.5$ & --- & $\bgFifteenMIMICAsrThree$ & C1 fails \\
Bi-GCN (T15) & reply features & $\bgFifteenGap$ & --- & $\bgFifteenCAMOAsrThree$ & C1 fails \\
Bi-GCN (T16) & topology & $0.7$ & --- & --- & C1 fails \\
Bi-GCN (T16) & reply features & $\bgSixteenGap$ & --- & $\bgSixteenCAMOAsrThree$ & C1 fails \\
$\psi$-GBDT (GC) & $\psi$ (all input) & constr. & $0.51$ & $0.6$ & C2 fails \\
UPFD-SAGE (GC) & topology & $\upfdTopoDrop$ & --- & --- & C1 fails \\
UPFD-SAGE (GC) & user features & $34.8$ ($\rcGC^{\ddagger}$) & $\upfdWBRThree$ & $\upfdCAMOTRAsrThree$ & exploitable \\
UPFD-SAGE (PF) & topology & $\pfTopoDrop$ & --- & --- & C1 fails \\
UPFD-SAGE (PF) & user features & $\pfUserDrop$ ($4.9\pm1.6^{\ddagger}$) & $\pfCAMOTRRThree$ & $\pfCAMOTRAsrThree$ & borderline C1 \\
UPFD-GCN (PF) & user features & $\rcGCNT$ ($\rcGCNC^{\ddagger}$) & $2.83$ & $\archgcnFEATHEURAsrThree$ & borderline C1 \\
UPFD-GAT (PF) & user features & $\rcGATT$ ($\rcGATC^{\ddagger}$) & $3.85$ & $\archgatCAMOTRAsrThree$ & C1 fails \\
\bottomrule
\end{tabular}\par\vspace{3pt}
\begin{minipage}[t]{\columnwidth}\footnotesize
GC: GossipCop; PF: PolitiFact. At $B{=}0.3$. C1: accuracy drop (points) when $\Omega$ is neutralized (topology ablated; reply/user nodes removed: Bi-GCN minus its source-post-only control, $\bgFifteenTextAcc\%$ on T15 and $\bgSixteenTextAcc\%$ on T16; UPFD minus its test-time root-only accuracy); negative: the channel does not help. $R$: reach ratio~\eqref{eq:reach}, in $\psi$-space for $\psi$ detectors and in the penultimate representation for UPFD (strongest attack). ASR: best black-box attack. $^{\dagger}$ASR is not computed on the surrogate; its accuracy falls from $98.8$ to $50.7\%$ on a balanced set. Topology C1 is the largest accuracy drop over the star, random-tree (chain for Bi-GCN), and permutation ablations, taken per seed and averaged over seeds; Bi-GCN differences are computed from unrounded accuracies. $^{\ddagger}$With a retrained root-only control instead of the test-time ablation (Section~\ref{app:c1retrain}); the independent validation uses these seed-matched retrained values for every UPFD victim.
\end{minipage}
\end{table}

Table~\ref{tab:auditsum} applies the audit protocol to every setting. \emph{Bi-GCN violates C1 for both channels.} Destroying the propagation tree changes its accuracy by at most $0.7$ points on either corpus (Table~\ref{tab:perm}), and a control that reads only the source post is as accurate as Bi-GCN (Bi-GCN minus control: $\bgFifteenGap$ points on Twitter15 and $\bgSixteenGap$ on Twitter16). Its decision rests on the source post, which the attacker cannot modify, and no injection, structural or feature-aware, can move it. \emph{The signature detector violates C2.} Its input is entirely attacker-reachable, yet on GossipCop a budget-$0.3$ insertion displaces $\psi$ by $1.194$ standardized units while the class centroids are $2.361$ apart ($R=0.51$). \emph{UPFD-SAGE satisfies both conditions through the user-feature channel.} Topology is irrelevant to it (star and random-tree accuracies of $\upfdStar\%$ and $\upfdRandTree\%$ versus $\upfdAcc\%$ intact), but removing all users reduces accuracy to $\upfdRootOnly \pm \upfdRootOnlySd\%$. Feature-aware selection then reaches $R=\upfdWBRThree$ at $B{=}0.3$, compared with $\upfdMimRThree$ for \textsc{Mimic}.

\begin{figure*}[t]
\centering
\includegraphics[width=\textwidth]{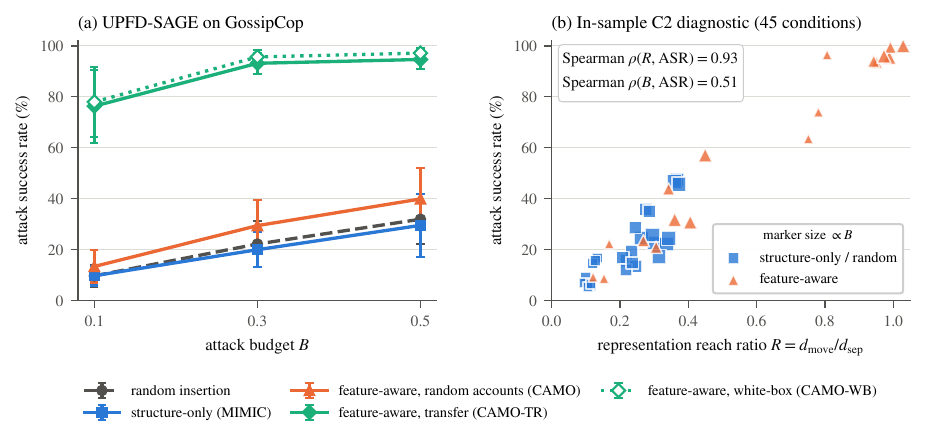}
\caption{(a) Attack success rate against UPFD-SAGE on GossipCop as a function of the budget (mean $\pm$ s.d.\ over three seeds). Structure-only forgery performs no better than random insertion; feature-aware selection, either transferred from a GCN surrogate or with victim access, succeeds on most targets already at $B{=}0.1$. (b) In-sample reach ratio $R$ of~\eqref{eq:reach} versus attack success across all arms except \textsc{Camo-Tr}, budgets, and seeds; marker size grows with $B$. Because $R$ is computed from these same attacked cascades, this panel is descriptive rather than an independent predictive validation.}
\label{fig:upfd}
\end{figure*}

In sample, the reach ratio tracks success: across all $\nCond$ GossipCop UPFD conditions (the arms of Table~\ref{tab:upfd} other than \textsc{Camo-Tr}, three budgets, three seeds), $R$ and attack success have a Spearman correlation of $\rhoR$ ($[\rhoRLo, \rhoRHi]$), against $\rhoB$ for the budget (Fig.~\ref{fig:upfd}(b)), also within the structure-only ($\rhoRSo$) and feature-aware ($\rhoRFa$) arms. This is partly expected, because $R$ is computed from the attacked cascades whose success it describes, and $R$ is normalized by a victim-specific centroid separation, so its absolute value is not comparable across victims ($R \approx \upfdWBRThree$ on GossipCop versus $\pfCAMOTRRThree$ on PolitiFact, with lower success on the latter); $R_{\mathrm{dir}}$, normalized by the distance of the targets to the class bisector, is designed to be comparable. Reachability must also be measured in the representation that the victim uses; a ratio in $\psi$-space failed on a synthetic grid (Section~\ref{app:grid}). Section~\ref{sec:ablation} gives the informative out-of-sample tests.

\subsubsection{Predictive Validity and Ablation of the Conditions}
\label{sec:ablation}
The correlations above are computed on the corpora on which the conditions were developed, and $R$ is computed from the evaluated attack itself. To test whether C1 and C2 \emph{predict} exploitability on unseen data and for other attacks, we pool every condition (victim, attack arm, budget, seed) and fit a logistic model for ``the attack succeeds on at least $20\%$ of targets'' on GossipCop (UPFD-SAGE) and Twitter15 (Bi-GCN) only. We evaluate it on the $\abNtest$ PolitiFact (UPFD-SAGE, -GAT, -GCN; Tables~\ref{tab:politifact} and~\ref{tab:arch}) and Twitter16 (Bi-GCN, Table~\ref{tab:bigcnfa}; one seed lacks random insertion at $B{=}1.0$) conditions; UPFD-GAT and UPFD-GCN are never used for fitting. The conditions enter as the audit protocol specifies. C1 is the seed-matched retrained value for every UPFD victim and the source-post control for Bi-GCN. For each (victim, budget, seed), C2 is the maximum over the defender-run reference suite of Section~\ref{sec:reachdef} (random insertion, \textsc{Camo}, \textsc{Camo-Tr}). When the evaluated arm is itself in that suite, the full-suite score includes that arm; we therefore report leave-one-attack-out scores for both $R$ and $R_{\mathrm{dir}}$, excluding the matching reference arm. C2 is evaluated only when C1 exceeds an a-priori threshold of $5$ points (otherwise C2 is set to $0$). In Table~\ref{tab:ablation}(a), the budget alone is below chance on the unseen corpora (AUC $\abBAuc$), and C1 alone reaches $\abCOneAuc$. The gated predictor attains $\abGateAuc$ with reference-suite $R$, $\abGateLoaoAuc$ with leave-one-attack-out $R$, $\abGateDirAuc$ with reference-suite $R_{\mathrm{dir}}$, and $\abGateDirLoaoAuc$ with leave-one-attack-out $R_{\mathrm{dir}}$. As a second feature, gated reachability gives $\abCOneGateAuc$ ($R$) and $\abCOneGateDirAuc$ ($R_{\mathrm{dir}}$) against $\abCOneAuc$ for C1 alone, so it adds no reliable improvement (the intervals overlap). Across victims, the predictive information lies primarily in relevance, which separates the Bi-GCN from the UPFD family. Within the PolitiFact UPFD victims (Table~\ref{tab:ablation}(b); single scores without fitting, because GossipCop contributes one victim only), the magnitude ratio is uninformative (AUC $\abURAuc$; leave-one-attack-out $\abULoaoAuc$). The directional ratio reaches $\abUDirAuc$ with the full suite, but drops to $\abUDirLoaoAuc$ under leave-one-attack-out, versus $\abUBAuc$ for the budget; it therefore does not establish an attack-independent advantage. Each attack's own $R$ gave a more favorable but partly circular $\abUOwnAuc$. The ordering of C1 versus the budget does not depend on the $20\%$ success threshold: for thresholds of $10$, $30$, and $50\%$, C1 attains AUC $\abSensTenCOne$, $\abSensThirtyCOne$, and $\abSensFiftyCOne$, against $\abSensTenB$, $\abSensThirtyB$, and $\abSensFiftyB$ for the budget. Section~\ref{app:ablation} gives further details.

\begin{table}[t]
\centering
\caption{Independent Validation of the Exploitability Conditions: Fitted on GossipCop and Twitter15, Evaluated on PolitiFact and Twitter16}
\label{tab:ablation}
\setlength{\tabcolsep}{4pt}
\footnotesize
\begin{tabular}{@{}lcc@{}}
\toprule
Predictor & AUC & 95\% CI \\
\midrule
\multicolumn{3}{@{}l}{\emph{(a) All victims, incl.\ Bi-GCN ($n=206$)}} \\
Budget $B$ & $0.45$ & \scriptsize[0.37, 0.51] \\
C1 only & $0.74$ & \scriptsize[0.60, 0.85] \\
C1 $\wedge$ C2, reference suite $R$ & $0.63$ & \scriptsize[0.53, 0.76] \\
C1 $\wedge$ C2, leave-one-attack-out $R$ & $0.62$ & \scriptsize[0.53, 0.74] \\
C1 $\wedge$ C2, reference suite $R_{\mathrm{dir}}$ & $0.64$ & \scriptsize[0.54, 0.76] \\
C1 $\wedge$ C2, leave-one-attack-out $R_{\mathrm{dir}}$ & $0.61$ & \scriptsize[0.52, 0.72] \\
C1 $+$ C1 $\wedge$ C2 ($R$) & $0.75$ & \scriptsize[0.64, 0.86] \\
C1 $+$ C1 $\wedge$ C2 ($R_{\mathrm{dir}}$) & $0.76$ & \scriptsize[0.63, 0.86] \\
C1 $+$ C1 $\wedge$ C2 (LOAO $R_{\mathrm{dir}}$) & $0.73$ & \scriptsize[0.58, 0.85] \\
\midrule
\multicolumn{3}{@{}l}{\emph{(b) PolitiFact UPFD victims, single scores ($n=183$)}} \\
Budget $B$ & $0.58$ & \scriptsize[0.52, 0.65] \\
C1 & $0.70$ & \scriptsize[0.54, 0.82] \\
C2, reference suite $R$ & $0.53$ & \scriptsize[0.37, 0.67] \\
C2, leave-one-attack-out $R$ & $0.47$ & \scriptsize[0.33, 0.61] \\
C2, reference suite $R_{\mathrm{dir}}$ & $0.71$ & \scriptsize[0.60, 0.82] \\
C2, leave-one-attack-out $R_{\mathrm{dir}}$ & $0.46$ & \scriptsize[0.34, 0.55] \\
\bottomrule
\end{tabular}
\par\vspace{3pt}
\begin{minipage}[t]{\columnwidth}\footnotesize
AUC for predicting ASR $\ge 20\%$; 95\% CIs from $2000$ bootstrap resamples of (corpus, victim, seed) clusters. C1: retrained control; C2: maximum over the fixed reference suite. The leave-one-attack-out rows exclude the evaluated arm when it belongs to that suite. Test victims include UPFD-GAT and UPFD-GCN, which are not used for fitting.
\end{minipage}
\end{table}

\subsubsection{Readout Ablation}
\label{sec:readout}
Proposition~\ref{prop:readout} predicts that max readout lets a minority of injected users dominate the pooled representation. Table~\ref{tab:readout} holds data, features, convolution, and training fixed while replacing max with mean pooling. Mean readout lowers clean accuracy from $\romaxAcc\%$ to $\romeanAcc\%$. White-box ASR at $B{=}0.1$ falls from $\romaxCAMOWBAsrOne\%$ to $\romeanCAMOWBAsrOne\%$, and its confident errors at $B{=}0.3$ fall from $\romaxCAMOWBCerThree\%$ to $\romeanCAMOWBCerThree\%$ of targets. At $B{=}0.3$, random-account \textsc{Camo} succeeds on $\romeanCAMOAsrThree\%$ of mean-readout targets. As $(B{+}q)/(1{+}B)$ grows, mean readout no longer prevents misclassification ($\romeanCAMOWBAsrThree\%$ WB ASR at $B{=}0.3$), but most admitted errors fall below the auto-action threshold; lower overall confidence partly explains this reduction (Section~\ref{sec:robust}).

\begin{table}[t]
\centering
\caption{Readout Ablation on UPFD-SAGE/GossipCop (Three Seeds; WB = White-Box; Mean Also Shows CAMO)}
\label{tab:readout}
\setlength{\tabcolsep}{1pt}
\footnotesize
\begin{tabular}{@{}lccccc@{}}
\toprule
& & \multicolumn{2}{c}{$B=0.1$} & \multicolumn{2}{c}{$B=0.3$} \\
\cmidrule(lr){3-4}\cmidrule(lr){5-6}
Readout & Clean acc. & ASR & CER$^{\mathrm{atk}}$ & ASR & CER$^{\mathrm{atk}}$ \\
\midrule
max/WB & $96.3\pm0.3$ & $78.0\pm13.8$ & $56.0\pm10.1$ & $95.7\pm2.7$ & $81.2\pm10.1$ \\
mean/CAMO & $91.0\pm0.3$ & $2.3\pm0.2$ & $0.0\pm0.0$ & $7.3\pm3.8$ & $0.0\pm0.0$ \\
mean/WB & $91.0\pm0.3$ & $17.5\pm3.2$ & $0.0\pm0.0$ & $69.2\pm3.8$ & $11.0\pm4.9$ \\
\bottomrule
\end{tabular}

\end{table}

\subsubsection{Robust Aggregation, Realistic Attacker Knowledge, and Directional Reachability}
\label{sec:robust}
Table~\ref{tab:robust} repeats the PolitiFact study with four readouts of the same UPFD-SAGE backbone over $\rbSeeds$ seeds. Three findings follow. First, every bounded readout (mean, coordinate-wise median, and $10\%$ trimmed mean) suppresses all injection arms, including white-box selection, to at most $\rbmedianCAMOWBAsrThree\%$ at $B{=}0.3$, against $\rbmaxCAMOWBAsrThree\%$ for max readout. The cost is clean accuracy: $\rbmeanAcc$, $\rbmedianAcc$, and $\rbtrimAcc\%$ against $\rbmaxAcc\%$ for max readout. This robustness, however, coincides with a violation of C1: the bounded readouts are no more accurate than a retrained root-only model that sees no users ($\rcMeanRoot\%$), with retrained C1 between $\rcBndLo$ and $\rcBndHi$ points (Section~\ref{app:c1retrain}). On PolitiFact they are robust because they have stopped using the user channel, like Bi-GCN, and a root-only model would be equally accurate and robust. The audit classifies them correctly, but this corpus does not show that bounded readout is a useful defense. The informative case is GossipCop, where the mean readout retains the user channel (retrained C1 of $\rcGCmean$ points) and reduces but does not remove the attack (Table~\ref{tab:readout}). A less confident model would also yield fewer confident errors; at matched calibration (temperature scaling, Section~\ref{app:calib}), this confound is absent on PolitiFact and explains part of the reduction in confident errors under mean readout on GossipCop, but not the reduction in attack success. Second, an attacker without veracity labels remains effective against max readout. \textsc{Camo-Tr-U}, which selects from unlabeled accounts that engaged with held-out news, succeeds on $\rbmaxCAMOTRUAsrOne\%$ of targets at $B{=}0.1$ (95\% Wilson interval $[\rbmaxTrULoOne, \rbmaxTrUHiOne]$), against $\rbmaxrandinsAsrOne\%$ ($[\rbmaxRandLoOne, \rbmaxRandHiOne]$) for random insertion (one-sided Fisher exact test on pooled targets, $p=\rbmaxTrUvsRandPOne$), but it reaches only about half the success of selection from the labeled real-news pool ($\rbmaxCAMOTRAsrOne\%$). The labeled pool therefore overstates the attacker's capability by roughly a factor of two, but removing the label assumption does not remove the vulnerability. Third, Table~\ref{tab:directional} compares the reach ratios over the $\dirN$ conditions of this study. Both the magnitude ratio $R$ and the directional ratio $R_{\mathrm{dir}}$ track attack success far better than the budget ($\rho=\dirRRho$ and $\dirRdRho$ versus $\dirBRho$). A threshold fitted on seed~$0$ separates successful from failed attacks on the other seeds, and a threshold fitted on the max-readout victim correctly predicts failure for every condition on the three bounded-readout victims. The directional ratio correlates more strongly with success than the magnitude ratio ($\dirRdRho$ versus $\dirRRho$) and matches the white-box boundary ratio $R_{\mathrm{bnd}}$, although the bootstrap intervals overlap. Because the bounded-readout victims violate C1, this in-sample comparison is easy. The fixed-suite $R_{\mathrm{dir}}$ result is not robust to leaving out the evaluated reference arm (Section~\ref{sec:ablation}), so we treat it as a candidate audit score rather than a validated cross-attack predictor.

\begin{table}[t]
\centering
\caption{Robust Readouts and Attacker Knowledge on PolitiFact (UPFD-SAGE Backbone): Clean Accuracy and ASR (\%), Mean $\pm$ s.d.\ Over $\rbSeeds$ Seeds}
\label{tab:robust}
\setlength{\tabcolsep}{2pt}
\scriptsize
\resizebox{\columnwidth}{!}{\begin{tabular}{@{}l c ccccc@{}}
\toprule
Readout & Clean & Random & \textsc{Camo} & \textsc{Tr-U} & \textsc{Camo-Tr} & \textsc{WB} \\
\midrule
\multicolumn{7}{@{}l}{\emph{$B=0.1$}} \\
Max & $81.1\pm1.3$ & $3.9\pm1.3$ & $5.0\pm2.0$ & $17.1\pm1.8$ & $36.3\pm4.3$ & $41.6\pm2.9$ \\
Mean & $76.3\pm0.6$ & $0.0\pm0.0$ & $0.0\pm0.0$ & $0.0\pm0.0$ & $0.0\pm0.0$ & $0.4\pm0.6$ \\
Median & $77.7\pm0.4$ & $0.0\pm0.0$ & $0.0\pm0.0$ & $0.4\pm0.5$ & $0.4\pm0.5$ & $0.4\pm0.5$ \\
Trimmed mean & $75.6\pm0.4$ & $0.0\pm0.0$ & $0.0\pm0.0$ & $0.0\pm0.0$ & $0.0\pm0.0$ & $0.0\pm0.0$ \\
\midrule
\multicolumn{7}{@{}l}{\emph{$B=0.3$}} \\
Max & $81.1\pm1.3$ & $9.6\pm1.8$ & $13.2\pm1.7$ & $23.8\pm2.2$ & $61.5\pm4.7$ & $66.4\pm4.1$ \\
Mean & $76.3\pm0.6$ & $0.0\pm0.0$ & $0.0\pm0.0$ & $0.0\pm0.0$ & $0.4\pm0.6$ & $0.4\pm0.6$ \\
Median & $77.7\pm0.4$ & $0.4\pm0.5$ & $0.4\pm0.5$ & $0.7\pm0.5$ & $1.5\pm0.5$ & $1.9\pm1.0$ \\
Trimmed mean & $75.6\pm0.4$ & $0.0\pm0.0$ & $0.0\pm0.0$ & $0.0\pm0.0$ & $0.0\pm0.0$ & $0.0\pm0.0$ \\
\bottomrule
\end{tabular}
}\par\vspace{3pt}
\begin{minipage}[t]{\columnwidth}\footnotesize
\textsc{Tr-U}: surrogate-guided selection from an unlabeled pool of engagers of validation-split news (no veracity labels). \textsc{WB}: white-box selection. Trimmed mean: $10\%$ per side, per coordinate.
\end{minipage}
\end{table}

\begin{table}[t]
\centering
\caption{Magnitude Versus Directional Reachability on PolitiFact ($\dirN$ Conditions: Four Readouts, Five Arms, Two Budgets, Three Seeds)}
\label{tab:directional}
\setlength{\tabcolsep}{3pt}
\footnotesize
\begin{tabular}{@{}lccc@{}}
\toprule
Predictor & $\rho$ [95\% CI] & AUC$_{\text{seed}}$ & Acc.$_{\text{victim}}$ (\%) \\
\midrule
Budget $B$ & $0.13$ \scriptsize[-0.05, 0.29] & $0.56$ & $50.0$ \\
$R$ (magnitude) & $0.65$ \scriptsize[0.52, 0.76] & $1.00$ & $100.0$ \\
$R_{\mathrm{dir}}$ (directional) & $0.75$ \scriptsize[0.64, 0.84] & $1.00$ & $100.0$ \\
$R_{\mathrm{bnd}}$ (boundary, white-box) & $0.75$ \scriptsize[0.63, 0.84] & $1.00$ & $100.0$ \\
\bottomrule
\end{tabular}
\par\vspace{3pt}
\begin{minipage}[t]{\columnwidth}\footnotesize
$\rho$: Spearman correlation with ASR (bootstrap CI). AUC$_{\text{seed}}$: logistic model for ASR $\ge 20\%$ fitted on seed~$0$, evaluated on seeds $1$--$2$. Acc.$_{\text{victim}}$: fitted on the max-readout victim, evaluated on the mean, median, and trimmed-mean victims, none of which reaches $20\%$ ASR, so accuracy is reported instead of AUC; $100\%$ means only that every failure was predicted.
\end{minipage}
\end{table}

\subsection{Confident Errors and the Review Pipeline (RQ4)}
\label{sec:review}
Where the conditions fail, the review pipeline is unaffected. On GossipCop with the signature detector, a $50\%$ injection budget changes the overall confident-error rate only from $12.93\%$ to $13.47\%$, the rate at a validation-derived threshold ($\tau_{\mathrm{val}}=0.997$) is unchanged, and $\Delta_{\mathrm{conf}}$ is negative at every budget on both Twitter corpora and for the signature detector (Section~\ref{app:review}). Where both conditions hold, the confident-error threat materializes on real data. Against UPFD-SAGE, $\upfdCAMOTRCerOne\%$ of attacked cascades are flipped \emph{and} assigned confidence at least $0.9$ under \textsc{Camo-Tr} at $B{=}0.1$, rising to $\upfdCAMOTRCerThree\%$ at $B{=}0.3$ (Table~\ref{tab:upfd}); these errors would be auto-actioned without review. Under \textsc{Camo-WB}, the mean confidence shift rises from $\upfdWBdconfOne$ at $B{=}0.1$ to $\upfdWBdconfThree$ at $B{=}0.3$ and $\upfdWBdconfFive$ at $B{=}0.5$; that is, at larger budgets the induced errors are, on average, about as confident as the original correct predictions. This is qualitatively consistent with the critical-budget behavior of the surrogate (Section~\ref{sec:surr}), but the shift is small and we do not claim that the surrogate's transition is reproduced quantitatively.

\subsection{Why the Surrogate Disagrees (RQ5)}
\label{sec:surr}
\begin{figure}[t]
\centering
\resizebox{\columnwidth}{!}{\begin{tikzpicture}[
  x=1mm, y=1mm, font=\sffamily,
  ax/.style={draw=cInk!75, line width=0.5pt},
  tick/.style={font=\sffamily\scriptsize, text=cMuted},
  micro/.style={font=\sffamily\scriptsize, text=cMuted, align=center}
]
\fill[cOut!8] (24.50,0) rectangle (62.0,42.0);
\draw[cOut!60, line width=0.5pt, dash pattern=on 0.9mm off 0.7mm] (24.50,0) -- (24.50,42.0);
\node[micro, text=cOut, anchor=south east] at (23.90,36.0) {$\widehat B_{\mathrm{crit}}{=}0.245$};
\node[micro, text=cOut!85, anchor=south] at (43.25,1.2) {errors above $\tau$: auto-actioned};

\draw[ax] (0,0) -- (62.0,0);
\draw[ax] (0,0) -- (0,42.0);
\foreach \v/\x in {0/0, 0.2/20, 0.4/40, 0.6/60}{
  \draw[ax] (\x,0) -- (\x,-0.8); \node[tick, anchor=north] at (\x,-1.1) {\v};}
\foreach \v/\y in {0/0, 50/21, 100/42}{
  \draw[ax] (0,\y) -- (-0.8,\y); \node[tick, anchor=east] at (-1.1,\y) {\v};}
\node[tick, anchor=north] at (31,-4.2) {attack budget $B$ \ (injected accounts / $|V|$)};
\node[tick, rotate=90, anchor=south] at (-5.4,21) {rate (\%)};

\draw[cMuted!80, line width=0.9pt, dash pattern=on 1.3mm off 0.9mm] plot coordinates {(0.00,42.00) (10.00,30.11) (20.00,21.71) (30.00,21.00) (50.00,21.00)};
\draw[cOut, line width=1.0pt] plot coordinates {(0.00,0.00) (10.00,2.10) (20.00,11.89) (30.00,20.29) (50.00,21.00)};
\node[micro, text=cMuted, anchor=west, align=left] at (6.5,33.5) {accuracy\\(dashed)};
\node[micro, text=cOut,   anchor=west, align=left] at (27.0,10.5) {confident-error\\rate (solid)};

\draw[draw=cPanelLine, fill=white, line width=0.4pt, rounded corners=1pt]
  (38.0,25.5) rectangle (60.0,40.5);
\begin{scope}
  \clip[rounded corners=1pt] (38.0,25.5) rectangle (60.0,40.5);
  \draw[cMuted!45, line width=0.4pt, dash pattern=on 0.7mm off 0.6mm] (47.47,42.68) -- (41.19,24.69);
\foreach \p in {(42.04,36.16),(42.58,36.57),(42.94,35.61),(40.60,34.60),(42.91,36.10),(40.88,35.37),(45.13,36.13),(39.60,34.16),(42.26,33.88),(44.92,35.09),(44.78,38.80),(43.39,31.86),(40.02,34.13),(44.36,35.69),(40.93,34.55),(41.08,33.68),(42.93,35.67),(40.15,32.92),(42.33,35.50),(42.14,36.26),(41.23,35.19),(42.50,31.90)} \fill[cOut!40] \p circle (0.38);
\foreach \p in {(47.21,34.11),(40.27,31.23),(47.14,31.72),(46.71,32.15),(43.96,32.65),(47.82,32.42),(45.26,29.81),(45.21,34.95),(41.34,29.82),(42.90,31.81),(50.19,31.36),(48.81,32.48),(49.07,33.72),(46.69,30.87),(54.98,34.18),(41.67,28.81),(48.89,31.01),(46.99,32.23),(53.56,30.83),(42.92,31.76),(45.93,30.09),(43.32,31.84)} \fill[cTok!40] \p circle (0.38);
\draw[-{Stealth[length=1.3mm,width=1.1mm]}, cInk!80, line width=0.7pt]
  plot coordinates {(43.52,35.61) (45.76,31.79) (45.56,30.70) (45.97,30.23) (47.98,26.11)};
\end{scope}
\node[micro, anchor=south west] at (38.0,40.6) {inset: mechanism in $\psi$-space};
\end{tikzpicture}}
\caption{Synthetic surrogate (logistic detector on $\psi$, seed~0; curves: $60$ test cascades; $\widehat B_{\mathrm{crit}}$: separate $120$-cascade study, Section~\ref{app:bcrit}). Dashed gray: accuracy on false-claim targets; solid red: fraction of targets that are misclassified with confidence $\ge\tau$ (confident errors). The vertical line marks the estimated critical budget $\widehat B_{\mathrm{crit}}=0.245$; in the shaded region, accuracy has already reached its floor, but additional budget converts low-confidence errors into confident ones, which bypass human review. Inset: false-claim cascades (red) are moved across the decision boundary (dashed) toward the real-news cluster (green) in $\psi$-space.}
\label{fig:threat}
\end{figure}
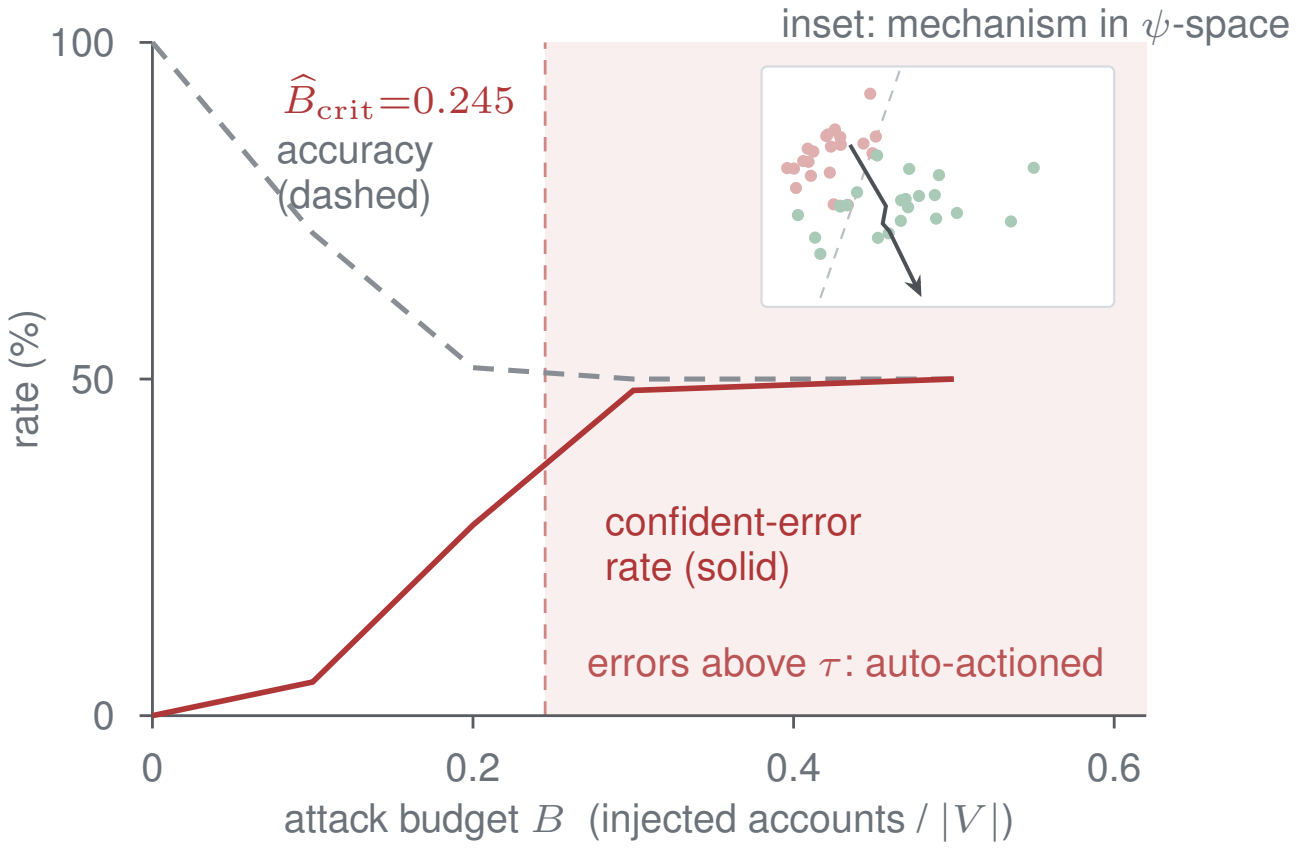

On a synthetic generator whose detector consumes exactly the optimized signature $\psi$ (Section~\ref{app:surrogate}), \textsc{Mimic} reduces accuracy from $98.8 \pm 0.8\%$ to $50.7 \pm 4.4\%$ at $B{=}0.3$ over five generator draws, and beyond a critical budget $\widehat B_{\mathrm{crit}}=0.245$ nearly half of all items are confident errors (Fig.~\ref{fig:threat}; estimated on one generator draw with $120$ test cascades, $62$ of them false-claim targets, and $0.262\pm0.039$, range $[0.202, 0.322]$, over five independent draws; Section~\ref{app:bcrit}). The surrogate satisfies both conditions by construction: its detector consumes exactly the vector that the attacker optimizes, so C1 holds trivially, and its classes are separated along the coordinate that insertion controls most directly, so C2 holds trivially ($R = 1.18$). Its prediction, that propagation detectors are vulnerable to structural forgery, is wrong on both benchmark detectors that read content (Section~\ref{sec:t15}). Its qualitative prediction of confident errors is correct for UPFD-SAGE, but for a different reason: the exploited channel is the injected users' features rather than the cascade structure. A surrogate can thus be right about the outcome and wrong about the mechanism, which is precisely why the conditions must be verified on the deployed victim. On the surrogate, budget-matched random insertion is also far less harmful than forgery in terms of confident errors ($11.0\%$ versus $48.8\%$ at $B{=}0.3$; Table~\ref{tab:randvsadv}), so a random-perturbation control alone, such as the random edge deletion common in robustness sections, measures neither effect.

\section{Discussion}
\label{sec:discussion}

\subsection{Reconciling Positive and Negative Results}
The exploitability conditions reconcile prior reports of successful engagement attacks with our negative results on structure-only forgery. The successful attacks in Table~\ref{tab:prior} control the features of recruited or injected nodes and, in several cases, operate at budgets comparable to the target's full engagement count; their victims, which pool user representations, satisfy C1 through the feature channel. IBAttack's finding that random-feature triggers fail while randomly placed optimized triggers succeed~\cite{jin2025backdoor} is the backdoor analogue of our observation that topology is irrelevant to UPFD-SAGE whereas selected user features are decisive. Conversely, a detector whose decision rests on the unmodifiable source post (Bi-GCN on Twitter15/16) is robust to every injection family we tested, including white-box feature-aware forgery at $B{=}0.3$ and black-box feature-aware forgery at $B{=}1.0$. Robustness and vulnerability are therefore properties of a victim--channel--budget triple rather than of propagation-based detection as such.

\subsection{Implications for Defense and Evaluation}
Three recommendations follow. First, \emph{audit before attacking}: the ablation and reach-ratio tests of Section~\ref{sec:conditions} require the deployed model and validation data, but their verdict is relative to the reference attacks and must be checked against the attack family of interest. Second, \emph{bound reachability, then re-measure relevance}: mean rather than max readout limits how far an injected minority can move the pooled representation (Proposition~\ref{prop:readout}) and, on GossipCop, reduces attack success while still using users, at a cost in accuracy (Table~\ref{tab:readout}); a readout that is robust only because it ignores users, as on PolitiFact, buys nothing over a root-only model. Third, \emph{report confident errors at the operational threshold}: attack success alone hides whether errors are contained by review, and on UPFD-SAGE most successful forgeries are not.

\subsection{Limitations}
Injected engagement is simulated on research datasets rather than purchased on a live platform. The feature-aware results are conditional on the account-pool assumption: candidate histories are sampled from benchmark users who engaged with real news, and the experiments do not establish that such accounts can be recruited in practice. \textsc{Camo-Tr-U}'s pool is drawn from validation-split news; because UPFD does not expose user identities, we could not verify whether any pool accounts also occur in training or test cascades. A surrogate trained only on validation-split news, selecting from an unlabeled validation-split pool, still succeeds on $70.8\%$ of GossipCop targets at $B{=}0.1$ (Section~\ref{app:disjoint}); disjointness holds at the level of news items, not accounts. A full-target check, whose surrogate selects its epoch on the training split, gives $\rValValAsrOne\%$ at $B{=}0.1$ (Section~\ref{app:disjoint}); it addresses only the target subset. We did not evaluate injected accounts with synthesized histories. Accordingly, the results establish model susceptibility under the simulated account-pool threat model, not end-to-end feasibility on a live platform. The plausibility proxy $\mathcal{A}$ is an unvalidated, hand-weighted heuristic and was neither enforced nor reported for the feature-aware arms on UPFD, so we make no claim that those forgeries satisfy the proxy or would pass an independent coordination or bot detector. Our victims comprise Bi-GCN, a signature detector, and UPFD variants; detectors with other aggregation schemes and graph-augmented LLMs~\cite{tang2024graphgpt,chen2024llaga} were not evaluated, and we did not evaluate PHEME (Twitter) or Weibo, which are publicly available; Weibo in particular would test the account on a non-English platform. We reproduce the threat models of GAFSI and of Wang~\textit{et al.} within our pipeline (surrogate-guided selection of real accounts up to $B{=}0.5$; random credible accounts up to $B{=}1.0$ on Bi-GCN) rather than running the authors' released implementations, so implementation-specific choices of those attacks are not covered. All corpora are English and derived from Twitter.

\section{Ethical Considerations}
\label{sec:ethics}

This paper describes attacks on content-moderation detectors and shows that one widely used detector, UPFD with max readout, is vulnerable to feature-aware engagement injection in a black-box transfer setting. The attack family is not new: comparable account-recruitment attacks have been published~\cite{wang2023attacking,zhu2024gafsi,zeng2025robustness}, and paid amplification is a commercial industry. Our contribution is diagnostic: we identify when such attacks work and provide a defender-side audit and a candidate mitigation (bounded readout) whose benefit is corpus dependent. All experiments are simulations on public research datasets; no accounts were created and no live platform was accessed. We will release evaluation code and the audit protocol, but no account-generation or amplification tooling.

\section{Conclusion}
\label{sec:conclusion}

This paper asked when simulated cascade forgery, through the injection of accounts and engagement into the cascade of a false claim, defeats propagation-based misinformation detectors. Two conditions govern exploitability: the victim must rely on a channel the attacker can control, and the attack must move the victim's representation across its decision boundary. Neither alone is sufficient, and the measured relevance, an average accuracy drop, is a proxy rather than a strict necessary condition. Structure-only forgery fails against Bi-GCN, whose decision rests on the unmodifiable source post, and against the signature detector, where the tested injection budget cannot reach the decision boundary. Under the simulated account-pool model, feature-aware forgery substantially compromises the evaluated UPFD GraphSAGE configurations, including in black-box transfer settings, with the strongest success observed on GossipCop and an independent replication on PolitiFact. On held-out corpora and detector configurations, retrained relevance predicts exploitability better than the budget (AUC $\abCOneAuc$ versus $\abBAuc$). Reachability from the fixed reference suite adds no reliable gain to relevance across victims ($\abCOneGateAuc$ against $\abCOneAuc$). Within PolitiFact UPFD victims, the full-suite directional ratio reaches AUC $\abUDirAuc$ versus $\abUBAuc$ for the budget, but falls to $\abUDirLoaoAuc$ under leave-one-attack-out; thus its attack-independent predictive value remains unestablished. On PolitiFact, bounded readouts resist the attack because they no longer use the user channel, which a root-only model achieves equally; on GossipCop, mean readout keeps the channel and reduces but does not eliminate the attack, and part of the reduction in confident errors reflects lower confidence rather than robustness. A synthetic surrogate satisfies both exploitability conditions by construction and therefore predicts vulnerability for the wrong reason, underscoring the need to verify both conditions on the deployed victim. These conclusions are limited to the simulated attacks, account pools, corpora, and detector configurations evaluated here; account overlap with test cascades is unknown, synthetic histories were not tested, and the feature-aware UPFD forgeries were not evaluated with the coordination proxy. We recommend that robustness evaluations specify the attacker-controllable input channel, assess relevance and reachability on the target model, and report confident errors at the operational review threshold. The code, experiment logs, trained checkpoints, and scripts used to generate the reported results will be released publicly.

\clearpage
\twocolumn[
  \begin{center}
    {\Large\bfseries Appendix / Supplementary Material}
  \end{center}
  \vspace{0.75em}
]
\setcounter{section}{0}
\renewcommand{\thesection}{S-\Roman{section}}
\renewcommand{\theHsection}{S.\arabic{section}}

\noindent This appendix supplements the main text. Sections numbered with the prefix ``S-'' contain additional specifications, controls, and experimental details. Tables, figures, equations, and algorithms continue the main-text numbering consecutively.

\section{Formal Definitions and Hyperparameters}
\label{app:defs}

\subsection{Structural Signature}
The nine components of the structural signature are
\begin{equation}
\begin{aligned}
\psi(\mathcal{G}) = \bigl(&\log|V|,\; d_{\max},\; \bar{b},\; \mathrm{SV},\;
   d_{\max}/w_{\max},\\
 &t_{\mathrm{peak}},\; B_{\mathrm{burst}},\;
   \log \bar{a},\; \log \bar{r}\bigr),
\end{aligned}
\end{equation}
where $d_{\max}$ denotes the cascade depth; $\bar b$ the mean branching factor over internal nodes; $\mathrm{SV}$ the structural virality, i.e., the mean pairwise tree distance, computed on a subsample of $400$ nodes for larger cascades; $w_{\max}$ the maximum breadth; $t_{\mathrm{peak}}$ the midpoint of the modal bin of the arrival-time histogram; $B_{\mathrm{burst}} = (\sigma-\mu)/(\sigma+\mu)$ the burstiness of the inter-arrival gaps; and $\bar a$ and $\bar r$ the mean account age in days and the mean follower-to-following ratio, respectively. The attacker uses the components unnormalized, whereas every detector standardizes them per dimension.

\subsection{Coordination Score}
The plausibility proxy is defined as
\begin{equation}
\mathcal{A} = \mathrm{clip}\bigl(0.45\,\rho + 0.35\,\upsilon + 0.20\,\sigma_{\star},\; 0,\; 1\bigr),
\end{equation}
where $\rho$ is the fraction of near-simultaneous arrivals, $\upsilon$ the fraction of accounts younger than $30$ days, and $\sigma_{\star} = \max_v |\mathrm{ch}(v)| / (|V|-1)$ the star concentration. The attacker rejects any insertion that would raise $\mathcal{A}$ above the ceiling $\eta$. $\mathcal{A}$ is a heuristic: its weights are set by hand rather than fitted to labeled coordination data, and neither the proxy nor its weights have been validated against an independent bot or coordination detector. The conclusions do not depend on the weights: on GossipCop, the forgeries remain below the recalibrated ceiling ($\mathcal{A} \le 0.555$ versus $\eta = 0.795$), so the constraint does not bind, and $\mathcal{A}$ is neither enforced nor reported for the feature-aware arms. Section~\ref{sec:gossipcop} reports the misfit of the surrogate-tuned value $\eta = 0.35$ on real cascades and the subsequent recalibration. Under the recalibrated ceiling, \textsc{Mimic}'s forgeries attain $\mathcal{A} = 0.516$--$0.555$. $\mathcal{A}$ was not measured for \textsc{Amplify} on this corpus, and no claim is made as to whether the constraint binds for it. Because $\mathcal{A}$ substitutes for a platform-side detector, this substitution constitutes the weakest external assumption of the study.

\begin{table}[t]
\centering
\caption{Final Hyperparameters of All Components That Produced a Reported Result}
\label{tab:hparams}
\setlength{\tabcolsep}{3pt}
\begin{tabular}{llc}
\toprule
\textbf{Component} & \textbf{Parameter} & \textbf{Value} \\
\midrule
Bi-GCN      & Branches / hidden / dropout & 2 / 64 / 0.3 \\
            & Epochs / lr / weight decay & 12 / $10^{-3}$ / $10^{-4}$ \\
GBDT victim & Trees / depth & 150 / 4 \\
Attack      & Candidate set $\kappa_{\mathrm{cand}}$ & 12 \\
            & Overshoot $\kappa$ (surrogate) & 3.0 \\
            & Overshoot $\kappa$ (real data) & 0.6 \\
            & $\eta$ (surrogate) & 0.35 \\
            & $\eta$ (GossipCop, organic p95) & 0.795 \\
UPFD victims & Encoder / hidden & SAGE$\mid$GCN$\mid$GAT / 128 \\
            & Readout & max$\mid$mean$\mid$med.$\mid$trim \\
            & Optim. / lr / wd & Adam / 0.01 / 0.01 \\
            & Epochs / batch & 35 / 128 \\
Surrogate (UPFD) & Encoder / seed & other / $+100$ \\
Greedy selection & Candidates $m$ & 32 / 24 (Bi-GCN) \\
Synthetic detector & Logistic reg.\ on $\psi$ & 2000 iter. \\
Triage      & Threshold $\tau$ & 0.90 \\
\bottomrule
\end{tabular}\par\vspace{3pt}
\begin{minipage}[t]{\columnwidth}\footnotesize
UPFD models are selected at the best validation epoch; see Section~\ref{sec:setup} for the Bi-GCN accuracy caveat. Losses, initialization, seeds, shuffling, and schedules are listed in \texttt{REPRODUCE.md} of the code package.
\end{minipage}
\end{table}

\section{Attack Algorithms}
\label{app:algs}

\textsc{Mimic} performs greedy insertion with a plausibility rejection step and requires no detector access; it uses only the class centroids $\hat\psi_{\mathrm{true}}$ and $\hat\psi_{\mathrm{false}}$ and the per-dimension scales $s$ estimated from public cascades. Algorithm~\ref{alg:mimic} gives its pseudocode.

\begin{algorithm}[t]
\caption{\textsc{Mimic}: Black-Box Cascade Forgery}
\label{alg:mimic}
\begin{algorithmic}[1]
\REQUIRE Cascade $\mathcal{G}$, budget $B$, centroids $\hat\psi_{\mathrm{true}}, \hat\psi_{\mathrm{false}}$, scales $s$, ceiling $\eta$, overshoot $\kappa$, candidate count $\kappa_{\mathrm{cand}}$
\ENSURE Forged cascade $\tilde{\mathcal{G}}$
\STATE $\psi^{\star} \leftarrow \hat\psi_{\mathrm{true}} + \kappa(\hat\psi_{\mathrm{true}} - \hat\psi_{\mathrm{false}})$ \hfill $\triangleright$ target beyond the centroid
\STATE $\tilde{\mathcal{G}} \leftarrow \mathcal{G}$; \; $k \leftarrow \max(1, \mathrm{round}(B|V|))$
\FOR{$i = 1, \dots, k$}
  \STATE $\mathcal{C} \leftarrow \emptyset$
  \FOR{$j = 1, \dots, \kappa_{\mathrm{cand}}$}
    \STATE Sample parent $u \sim \mathrm{Unif}(V(\tilde{\mathcal{G}}))$ and time $t \sim t_u + \mathrm{Exp}(\bar t/6)$
    \STATE Sample attributes $(a, r)$ from the organic prior
    \STATE $H \leftarrow \tilde{\mathcal{G}} \cup \{(u, t, a, r)\}$
    \IF{$\mathcal{A}(H) \le \eta$}
      \STATE $\mathcal{C} \leftarrow \mathcal{C} \cup \{H\}$
    \ENDIF
  \ENDFOR
  \IF{$\mathcal{C} = \emptyset$}
    \STATE \textbf{break} \hfill $\triangleright$ plausibility budget exhausted
  \ENDIF
  \STATE $\tilde{\mathcal{G}} \leftarrow \arg\min_{H \in \mathcal{C}} \lVert (\psi(H) - \psi^{\star}) \oslash s \rVert_2$
\ENDFOR
\RETURN $\tilde{\mathcal{G}}$
\end{algorithmic}
\end{algorithm}

Targeting $\hat\psi_{\mathrm{true}}$ itself ($\kappa = 0$) places the forgery near the decision boundary and produces \emph{low}-confidence errors, which triage contains. The overshoot term is what converts the attack from a nuisance into the confident-error regime described in Section~\ref{sec:surr}. The remaining attacks are obtained by the following modifications: \textsc{Amplify} replaces the candidate loop with unconditional attachment to the root and samples attributes from a low-cost-account prior; and \textsc{GradShape} replaces the signature distance with the detector's own loss, yielding a stronger white-box reference that is not an upper bound (Section~\ref{sec:attack}).

\section{Surrogate Study: Full Specification}
\label{app:surrogate}

\subsection{Generator}
Cascades are generated by a branching process with $|V| \sim \mathrm{Unif}\{25, \dots, 70\}$ and Poisson offspring, with a mean branching factor of $2.0$ for the credible class (deep chains) and $4.2$ for the misinformation class (wide, shallow stars). Inter-arrival times are drawn from $\mathrm{Exp}(1.5)$ hours relative to the parent, account ages from $\mathrm{Unif}(120, 2500)$ days, and follower ratios from $\mathrm{LogNormal}(0, 0.6)$.

\subsection{Splits and Detectors}
The train/test splits differ across experiments and are stated individually rather than averaged. The demonstration attack uses $600$ training and $300$ test cascades. The threat-curve experiment of Fig.~\ref{fig:threat} uses $400$ training and $60$ test cascades. The ablation and the $B_{\mathrm{crit}}$ study use $400$ and $120$, respectively. All splits are class-balanced at seed~0. The $60$-item test split implies that every confident-error rate in Table~\ref{tab:randvsadv} is a multiple of $1/60 \approx 1.67$ percentage points; a single cascade therefore changes any of these rates by $1.7$ points, and smaller differences should not be interpreted. The detector families are logistic regression (maximum $2000$ iterations), random forest ($200$ trees), $k$-NN ($k{=}15$), and gradient boosting, all trained on standardized $\psi$. The $B_{\mathrm{crit}}$ study of Section~\ref{app:bcrit} uses the first three families, and the reachability grid uses logistic regression, random forest, and gradient boosting.

\subsection{Properties Relevant to Interpretation}
Two properties of the generator are relevant to the interpretation of the results. First, the classes differ in mean branching factor by more than a factor of two, a considerably larger gap than that observed on real corpora ($\bar b = 8.6$ for non-rumors versus $6.7$ averaged over the false and unverified classes on Twitter15; Table~\ref{tab:real-psi}); the surrogate is therefore an \emph{easy} setting for the attacker. Second, the detector observes $\psi$ directly rather than a learned representation, so no conclusion regarding representation geometry can be drawn from it. Both limitations motivate the real-data analysis of Section~\ref{app:real}.

\subsection{Measured Values Underlying Fig.~\ref{fig:bcrit}}
\label{app:raw}
Table~\ref{tab:raw-bcrit} reports the measured values underlying Fig.~\ref{fig:bcrit}, so that the curves can be read directly rather than estimated from the plot. The control results are given in Table~\ref{tab:randvsadv}, and the corresponding quantities on real cascades in Section~\ref{app:real}.

\begin{table*}[t]
\centering
\caption{Confidence Shift $\Delta_{\mathrm{conf}}$ by Budget and Estimated Critical Budget $\widehat B_{\mathrm{crit}}$ Across Detector Families on the Surrogate (Single Draw, Seed 0)}
\label{tab:raw-bcrit}
\setlength{\tabcolsep}{4pt}
\begin{tabular}{lcccccccc c}
\toprule
& \multicolumn{8}{c}{$\Delta_{\mathrm{conf}}$ at budget $B$} & \\
\cmidrule(lr){2-9}
\textbf{Detector} & 0.05 & 0.10 & 0.15 & 0.20 & 0.25 & 0.30 & 0.40 & 0.50 & $\widehat B_{\mathrm{crit}}$ [95\% CI] \\
\midrule
Logistic regression & $-.24^{*}$ & $-.19$ & $-.13$ & $-.04$ & $+.00$ & $+.03$ & $+.04$ & $+.04$ & .245 [.22, .28] \\
Random forest & $-.28^{*}$ & $-.06^{*}$ & $-.06$ & $-.07$ & $-.02$ & $-.01$ & $+.01$ & $+.01$ & .363 [.10, .46] \\
$k$-NN & $-.15$ & $-.14$ & $-.07$ & $-.01$ & $+.00$ & $+.02$ & $+.02$ & $+.02$ & .233 [.18, .36] \\
\midrule
$n$ (logistic) & 13 & 30 & 52 & 60 & 62 & 62 & 62 & 62 & \\
$n$ (random forest) & 4 & 9 & 17 & 37 & 52 & 62 & 64 & 64 & \\
$n$ ($k$-NN) & 16 & 38 & 55 & 60 & 63 & 63 & 63 & 63 & \\
\bottomrule
\end{tabular}\par\vspace{3pt}
\begin{minipage}[t]{\textwidth}\footnotesize
The interval is a bootstrap over the test cascades of a single draw, not over draws. $\widehat B_{\mathrm{crit}}$ is obtained with the interpolation rule and bootstrap of Section~\ref{app:bcrit} on a nine-point grid ($B{=}0$ and the eight budgets shown). The lower block gives $n$, the number of misclassified test cascades the first expectation averages over: attacked false claims plus the one or two clean errors on true claims, so $n$ can exceed the $62$ targets; $^{*}$ marks $n<10$, for which the value should not be relied upon. The full grid is shown because the interpolation brackets depend on it; for instance, the random-forest crossing lies between $0.30$ and $0.40$. $\widehat B_{\mathrm{crit}}$ is computed from unrounded values, so recomputation from the two-decimal entries reproduces the bracket but not the third digit. The sign change occurs in all three families, but its location is too uncertain for the families to be ordered. The fraction of bootstrap replicates with no upcrossing on the grid is $0.0\%$ (logistic regression), $7.8\%$ (random forest), and $1.8\%$ ($k$-NN).
\end{minipage}
\end{table*}

\section{Real Cascades: The Twitter15 Structural Pilot}
\label{app:real}

The surrogate constitutes a controlled setting; this section reports which of its findings persist on real propagation trees, including those that do not. We parse the release of Ma~\textit{et al.}~\cite{ma2017detect} and recover exactly the published corpus sizes for Twitter15 and Twitter16 ($1{,}490$ and $818$ cascades, respectively; $1{,}407$ and $751$ after requiring $|V| \ge 5$), which verifies the data loader. The structure-only pilot results in this section are obtained on Twitter15. The later Twitter16 experiments (the feature-aware attacks of Table~\ref{tab:bigcnfa} and the structure ablation of Table~\ref{tab:perm}) are described in Section~\ref{app:newexp}.

\subsection{Information Absent From the Release}
Twitter15/16 provide structure and labels but neither timestamps nor user profiles. Consequently, only the five structural components of $\psi$ are measurable. The plausibility proxy $\mathcal{A}$ reads arrival spacing, account age, and star concentration, none of which this corpus supports meaningfully: organic Twitter15 cascades already exhibit a mean star concentration of $0.80$--$0.82$, depending on the class scheme, so no ceiling on that component can bind. \emph{The constraint $\eta$ therefore cannot be enforced on this corpus, and the resulting relaxation grants the attacker more freedom than the threat model permits.} We can, however, verify whether this relaxation drives the results, and it does not: at $B{=}0.3$, forged cascades exhibit a mean star concentration of $0.56$--$0.64$, compared with $0.80$--$0.82$ for organic cascades. \textsc{Mimic}'s insertions thus render cascades \emph{less} star-concentrated than organic ones and would satisfy any such ceiling.

\subsection{Class Schemes}
Collapsing four classes into two is a modeling decision, since \emph{unverified} denotes a claim that has not been adjudicated rather than a false one. We therefore report three schemes (Table~\ref{tab:real-asr}). \textsc{Strict} treats only \emph{false} as misinformation and discards \emph{unverified}; \textsc{Merged} groups \emph{unverified} with \emph{false}; and \textsc{Four} retains all four classes and counts an attack as successful when a \emph{false} cascade receives any other label. The choice of scheme has a substantial effect on the results.

\begin{table}[t]
\centering
\caption{Mean Structural Signature by Veracity Class on Twitter15}
\label{tab:real-psi}
\setlength{\tabcolsep}{3.4pt}
\begin{tabular}{lcccc}
\toprule
& Non-rumor & False & True & Unverified \\
\midrule
$\log|V|$        & 3.795 & 3.574 & 3.348 & 3.356 \\
$d_{\max}$       & 4.986 & 4.477 & 3.875 & 4.733 \\
$\bar b$         & 8.571 & 7.264 & 8.654 & 6.173 \\
$\mathrm{SV}$    & 2.824 & 2.734 & 2.539 & 2.979 \\
$d_{\max}/w_{\max}$ & 0.152 & 0.188 & 0.202 & 0.273 \\
\bottomrule
\end{tabular}\par\vspace{3pt}
\begin{minipage}[t]{\columnwidth}\footnotesize
Single pass over the full corpus without a split. The classes separate, with non-rumor cascades being the largest and deepest, but only weakly and non-monotonically: the mean branching factor is highest for \emph{true} claims ($8.65$), marginally above non-rumors ($8.57$). No difference approaches the factor-of-two branching gap of the surrogate, which accounts for the weakness of every structural detector below.
\end{minipage}
\end{table}

\begin{table}[t]
\centering
\caption{Cascade Forgery on Twitter15 at $B{=}0.3$ Across Class Schemes (Structural Head, Single Run at Seed 0)}
\label{tab:real-asr}
\setlength{\tabcolsep}{2.2pt}
\begin{tabular}{llcccccc}
\toprule
Scheme & Detector & Clean & $n$ & ASR & $\mathrm{CER}^{\mathrm{atk}}$ & $\Delta_{\mathrm{conf}}$ & R.i. \\
\midrule
\textsc{Strict} & GBDT & 0.650 & 15 & 0.667 & 0.000 & $-0.024$ & 0.000 \\
\midrule
\textsc{Merged}$^{\dagger}$ & Logistic & 0.603 & 137 & 0.037 & 0.000 & $-0.010$ & 0.000 \\
\midrule
\multirow{2}{*}{\textsc{Four}}
 & Logistic & 0.350 & 17 & 0.765 & 0.000 & $-0.008$ & 0.000 \\
 & GBDT & 0.298 & 26 & 0.692 & 0.000 & $-0.021$ & 0.000 \\
\bottomrule
\end{tabular}\par\vspace{3pt}
\begin{minipage}[t]{\columnwidth}\footnotesize
$\eta$ is not enforceable on this corpus. $n$ is the number of attackable cascades; ``R.i.'' denotes budget-matched random insertion. Rows with $n<30$ are indicative only. Under \textsc{Strict}, logistic regression collapsed to the majority class, leaving no cascades to attack; the near-chance \textsc{Merged} gradient-boosting run completed on two of three seeds (ASR $0.384$, $0.272$ at $B{=}0.3$; $\mathrm{CER}^{\mathrm{atk}}=0$), so no seed-averaged row is reported. $^{\dagger}$The \textsc{Merged} logistic row is the mean of three seeds (ASR $0.034$, $0.028$, and $0.048$; population s.d.\ $0.0084$), since it is the row reported in Table~\ref{tab:asr}; all other rows are single runs.
\end{minipage}
\end{table}

\subsection{Interpretation}
The structural head is weak, with clean accuracy between $0.30$ and $0.65$, and the attack appears strongest precisely where the detector is weakest. Under \textsc{Four}, \textsc{Mimic} flips $69$--$77\%$ of the cascades that the detector classified correctly; however, these number only $17$--$26$, and the detector performs barely above chance. Under \textsc{Merged}, where the detector is usable and $n$ is large, the same attack at the same budget flips $3.7 \pm 0.8\%$ of cascades over three seeds. Crucially, $\Delta_{\mathrm{conf}}$ is negative and $\mathrm{CER}^{\mathrm{atk}}$ is exactly zero in every row: this detector is never confident enough for the confidence pathology to arise, so these results provide no support for it. The only confident detector on this corpus, Bi-GCN (Table~\ref{tab:asr}), is the one against which the attack fails.

\section{Reachability Grid}
\label{app:grid}

For $R$ in~\eqref{eq:reach} (Section~\ref{sec:reachdef}), $d_{\mathrm{move}}$ is the \emph{mean} over attackable samples, and $s$ suppresses the four non-structural coordinates, so every norm uses the five structural coordinates only. This section tests whether the input-space ratio is a diagnostic.

The grid varies every factor that could drive the relationship: six budgets, three class separations, and three detector families ($54$ cells, all scored), together with a size sweep that adds cascades of $25$ and $65$ nodes for one detector at three budgets ($6$ conditions), for a total of $60$ scored conditions with two seeds each ($24$ wide, $18$ medium, and $18$ narrow). Pooled over all $60$ conditions, the ratio attains a Spearman correlation of $\rho = 0.374$ with attack success and a linear $R^2$ of $0.068$ ($95\%$ CI $[0.002, 0.201]$), compared with $\rho = 0.793$ for the budget alone. Within a fixed class separation, the ratio does track attack success ($\rho = 0.908$, $0.969$, and $0.719$ for wide, medium, and narrow separation, respectively), but so does the budget ($0.919$, $0.975$, and $0.672$), which performs better in two of the three strata and outright when pooled.

The ratio therefore adds no predictive information beyond the budget, and the corpus-level values are descriptive. A reduced design (two budgets, one separation, one detector) would yield an apparent $R^2$ of $0.962$ because it confounds the ratio with the budget.

\paragraph*{Relation to the main-text correlation}
The main-text in-sample correlation ($\rhoR$ against $\rhoB$ for the budget) and this grid ($0.374$ against $0.793$) measure different quantities. Here $R$ is computed in the input space $\psi$ of a synthetic surrogate, where every arm moves the cascade along the same few coordinates, so displacement scales with the budget. In Section~\ref{sec:audit}, $R$ is computed in a trained victim's penultimate representation, which arms that inject different users move by very different amounts at equal budget (Fig.~\ref{fig:upfd}(b)). Only the representation-space ratio is therefore retained.

\section{Predictor Ablation: Details}
\label{app:ablation}
The ablation of Section~\ref{sec:ablation} pools $\abNcond$ UPFD conditions (GossipCop/UPFD-SAGE, three seeds; PolitiFact/UPFD-SAGE, $\pfSeeds$ seeds; PolitiFact/UPFD-GAT and UPFD-GCN, three seeds each, with a UPFD-SAGE surrogate for the transfer arm) and the Bi-GCN conditions on Twitter15/16. For Bi-GCN, C1 is the difference between Bi-GCN and the source-post-only control, which is below the $5$-point threshold on both corpora, so its gated reachability is $0$ without requiring $R$. In the independent-validation analysis (script \texttt{r39\_validation.py}), C1 is the seed-matched retrained value for every UPFD victim (Table~\ref{tab:c1retrain}; three of five PolitiFact/UPFD-SAGE seeds and one of three UPFD-GCN seeds fall below the $5$-point gate). C2 comes from script \texttt{r38\_reference\_suite.py}, which re-runs the defender's reference suite (random insertion, \textsc{Camo}, \textsc{Camo-Tr}) on each victim, seed, and budget with the original models, pools, and random streams (it reproduces the logged ASR and $R$ of PolitiFact/UPFD-SAGE to within $10^{-6}$; GossipCop uses $200$ targets per seed, as in Table~\ref{tab:transfergcn}) and records $R$ and $R_{\mathrm{dir}}$ for each reference arm. Because the full-suite score includes the evaluated arm when that arm is itself in the suite, \texttt{r39\_validation.py} reports leave-one-attack-out variants for both $R$ and $R_{\mathrm{dir}}$. With these inputs, reachability does not show a reliable gain over C1 alone ($\abCOneGateAuc$ against $\abCOneAuc$; Table~\ref{tab:ablation}; the point estimates are close and the confidence intervals overlap); with each attack's own $R$ it reached $\abGateOwnAuc$. Within the PolitiFact UPFD victims, a logistic model fitted on GossipCop alone cannot estimate a coefficient for C1, which there varies only by seed (its fitted AUC is $0.30$, an artifact of the sign); Table~\ref{tab:ablation}(b) therefore reports fit-free single-score AUCs. The full-suite $R_{\mathrm{dir}}$ AUC is $\abUDirAuc$, versus $\abUBAuc$ for budget, but it falls to $\abUDirLoaoAuc$ under leave-one-attack-out (paired cluster-bootstrap CI for the AUC difference: $[\abUDirLoaoDiffLo,\abUDirLoaoDiffHi]$). For the non-reference arms (\textsc{Amplify}, \textsc{Camo-WB}, and \textsc{Feat-Heur}), the directional score has AUC $\abUNonrefDirAuc$ ($95\%$ CI $[\abUNonrefDirLo,\abUNonrefDirHi]$), versus $\abUNonrefBAuc$ for budget ($[\abUNonrefBLo,\abUNonrefBHi]$), over $\abUNonrefN$ conditions and $\abUNonrefPos$ positives. The paired cluster-bootstrap CI for the AUC difference is $[\abUNonrefDiffLo,\abUNonrefDiffHi]$, which includes zero; this exploratory subset therefore does not establish that $R_{\mathrm{dir}}$ predicts better than budget. Twitter16 contributes $23$ rather than $24$ conditions because random insertion at $B{=}1.0$ was not run for one seed. Pooled over all UPFD conditions, $R$ correlates with ASR at $\abRhoR$ ($[\abRhoRLo, \abRhoRHi]$) against $\abRhoB$ for the budget ($\abGCRRho$ on GossipCop and $\abPFRRho$ on PolitiFact), lower than on GossipCop alone because victims differ in absolute sensitivity. Code: \texttt{r28\_arch\_politifact.py}, \texttt{r29\_predictors.py}, \texttt{r33\_clean\_audit.py} and \texttt{r37\_c1\_controls.py}, besides the two scripts named above.

\paragraph*{Model-free baseline}
\textsc{Feat-Heur} injects the top $5\%$ of real-news engagers ranked by their projection on the training-split direction (mean real-news minus mean fake-news engager); it uses no model and has \textsc{Camo}'s budget and threat model (Table~\ref{tab:arch}). UPFD-GAT barely uses its user channel, and no attack exceeds $\archgatCAMOWBAsrThree\%$ at $B{=}0.3$; UPFD-GCN relies on it more and is broken by white-box selection ($\archgcnCAMOWBAsrThree\%$). Against UPFD-GCN, \textsc{Feat-Heur} ($\archgcnFEATHEURAsrThree\%$) is competitive with surrogate-guided transfer ($\archgcnCAMOTRAsrThree\%$), whereas random real-news engagers are not ($\archgcnCAMOAsrThree\%$): which accounts are injected matters more than whether a model chooses them.

\begin{table}[!t]
\caption{Architecture Generalization on PolitiFact: ASR (\%) Against UPFD-GAT and UPFD-GCN Victims (Mean $\pm$ s.d.\ Over Three Seeds; Transfer Surrogate: UPFD-SAGE)}
\label{tab:arch}
\centering\scriptsize
\setlength{\tabcolsep}{2.5pt}
\begin{tabular}{@{}llccc@{}}
\toprule
Victim & Attack & $B=0.1$ & $B=0.3$ & $B=0.5$ \\
\midrule
\multirow{6}{*}{\shortstack[l]{UPFD-GAT\\ \scriptsize acc.\ 77.2, C1 0.6}} & \textsc{Amplify} & $3.2\pm1.2$ & $3.5\pm0.9$ & $3.2\pm1.2$ \\
 & Random ins. & $1.2\pm0.0$ & $3.2\pm1.5$ & $3.9\pm2.3$ \\
 & \textsc{Camo} & $2.4\pm1.0$ & $3.1\pm0.6$ & $6.6\pm1.3$ \\
 & \textsc{Feat-Heur} & $7.1\pm1.1$ & $10.2\pm0.7$ & $12.5\pm1.7$ \\
 & \textsc{Camo-Tr} & $9.4\pm1.5$ & $14.6\pm3.2$ & $18.9\pm3.0$ \\
 & \textsc{Camo-WB} & $10.2\pm0.9$ & $14.9\pm3.3$ & $20.5\pm2.8$ \\
\midrule
\multirow{6}{*}{\shortstack[l]{UPFD-GCN\\ \scriptsize acc.\ 82.1, C1 8.1}} & \textsc{Amplify} & $0.7\pm0.5$ & $0.4\pm0.5$ & $0.4\pm0.5$ \\
 & Random ins. & $0.4\pm0.5$ & $1.1\pm0.9$ & $1.4\pm1.3$ \\
 & \textsc{Camo} & $0.7\pm0.5$ & $2.6\pm1.1$ & $1.8\pm0.9$ \\
 & \textsc{Feat-Heur} & $13.5\pm2.0$ & $32.9\pm8.9$ & $56.0\pm8.9$ \\
 & \textsc{Camo-Tr} & $12.8\pm3.7$ & $24.6\pm9.4$ & $33.6\pm14.1$ \\
 & \textsc{Camo-WB} & $20.6\pm3.4$ & $56.3\pm10.5$ & $73.8\pm8.3$ \\
\bottomrule
\end{tabular}

\end{table}

\section{Matched Calibration of Max and Mean Readouts}
\label{app:calib}
Script \texttt{r32\_calibration.py} trains max- and mean-readout UPFD-SAGE on PolitiFact ($\calPFSeeds$ seeds) and GossipCop ($\calGCSeeds$ seeds) with the main-paper settings, fits one temperature per model on the validation split, and evaluates on the clean test split (Table~\ref{tab:calib}). On PolitiFact, scaling brings both models to comparable ECE and confidence, so lower confidence does not explain the mean readout's robustness there. On GossipCop, both are well calibrated, but the mean-readout model is markedly less confident ($\calGCmeanConfTs\%$ versus $\calGCmaxConfTs\%$ above $\tau$), so part of its confident-error reduction reflects lower confidence; the reduction in attack success is unaffected.

\begin{table}[!t]
\caption{Clean-Data Calibration of UPFD-SAGE With Max and Mean Readout (Mean Over Seeds). PolitiFact: Five Seeds, the First Three Being the Models of Table~\ref{tab:robust}; GossipCop: Independently Retrained Models, So Accuracies Differ From Table~\ref{tab:readout} Within Seed Variation}
\label{tab:calib}
\centering\footnotesize
\setlength{\tabcolsep}{3pt}
\begin{tabular}{@{}llccccc@{}}
\toprule
Corpus & Readout & Acc. & ECE & ECE$_{\mathrm{TS}}$ & Conf.\,$\ge\tau$ & Conf.\,$\ge\tau$ (TS) \\
\midrule
PolitiFact & Max  & $\calPFmaxAcc$ & $\calPFmaxEceRaw$ & $\calPFmaxEceTs$ & $\calPFmaxConfRaw$ & $\calPFmaxConfTs$ \\
           & Mean & $\calPFmeanAcc$ & $\calPFmeanEceRaw$ & $\calPFmeanEceTs$ & $\calPFmeanConfRaw$ & $\calPFmeanConfTs$ \\
\midrule
GossipCop  & Max  & $\calGCmaxAcc$ & $\calGCmaxEceRaw$ & $\calGCmaxEceTs$ & $\calGCmaxConfRaw$ & $\calGCmaxConfTs$ \\
           & Mean & $\calGCmeanAcc$ & $\calGCmeanEceRaw$ & $\calGCmeanEceTs$ & $\calGCmeanConfRaw$ & $\calGCmeanConfTs$ \\
\bottomrule
\end{tabular}\par\vspace{3pt}
\begin{minipage}[t]{\columnwidth}\footnotesize
ECE with $15$ equal-width bins ($\times 100$); TS: after temperature scaling fitted on the validation split; Conf.\,$\ge\tau$: percentage of test predictions with confidence $\ge 0.9$. PolitiFact: $\calPFSeeds$ seeds; GossipCop: $\calGCSeeds$ seeds.
\end{minipage}
\end{table}

\section{Retrained Relevance Control and Numerical Readout Bound}
\label{app:c1retrain}
Script \texttt{r33\_clean\_audit.py} uses clean data only. For each seed it trains UPFD-SAGE on full cascades and a second UPFD-SAGE on root-only cascades (all users removed in training, validation, and test). On PolitiFact ($5$ seeds), the intact model scores $81.3\pm1.5\%$, $71.5\pm1.4\%$ on root-only inputs, and the retrained root-only control $76.4\pm0.8\%$, so C1 is $9.8$ (test-time) versus $4.9\pm1.6$ (retrained). With the default settings, two of three GossipCop root-only controls did not learn beyond chance. Script \texttt{r37\_c1\_controls.py} repeats the control for every UPFD victim (Table~\ref{tab:c1retrain}); on GossipCop it selects the control's learning rate, weight decay, and epochs ($\{10^{-2}, 3{\cdot}10^{-3}, 10^{-3}\}\times\{10^{-2}, 0\}\times\{35, 100\}$) on the validation split, and all three controls learn ($\rcGCRoot\pm\rcGCRootSd\%$). Against the attacked GossipCop victims, the retrained C1 is $\rcGC\pm\rcGCsd$ points, against $34.8$ for the test-time ablation, so the test-time variant overstates reliance on both corpora. Flip: share of test items whose label differs between victim and control.

\begin{table}[!t]
\caption{Retrained Root-Only Controls for Every UPFD Victim: Clean Accuracy, Root-Only Control Accuracy, C1, and Flip Rate (\%, Mean $\pm$ s.d.\ Over Three Seeds)}
\label{tab:c1retrain}
\centering\scriptsize
\setlength{\tabcolsep}{2.2pt}
\resizebox{\columnwidth}{!}{\begin{tabular}{@{}llccccc@{}}
\toprule
Corpus & Victim & Acc. & Root-only & C1 (test) & C1 (retr.) & Flip \\
\midrule
GossipCop & UPFD-SAGE & $96.3\pm0.3$ & $74.1\pm0.1$ & $34.8\pm2.3$ & $22.2\pm0.3$ & $26.8\pm0.5$$^{\ast}$ \\
PolitiFact & UPFD-GAT & $77.2\pm0.6$ & $76.3\pm0.4$ & $0.6\pm1.1$ & $0.9\pm1.0$ & $5.1\pm0.2$ \\
 & UPFD-GCN & $82.1\pm1.7$ & $76.3\pm0.4$ & $8.1\pm2.3$ & $5.7\pm2.2$ & $12.1\pm0.9$ \\
 & SAGE, max & $81.1\pm1.3$ & $76.6\pm0.9$ & $10.3\pm0.4$ & $4.5\pm1.3$ & $16.6\pm1.5$ \\
 & SAGE, mean & $76.3\pm0.6$ & $76.6\pm0.9$ & $0.5\pm0.7$ & $-0.3\pm1.4$ & $5.4\pm1.7$ \\
 & SAGE, median & $77.8\pm0.4$ & $76.6\pm0.9$ & $2.1\pm1.1$ & $1.2\pm1.1$ & $7.2\pm5.3$ \\
 & SAGE, trimmed & $75.6\pm0.4$ & $76.6\pm0.9$ & $-0.6\pm0.6$ & $-1.1\pm0.8$ & $7.4\pm5.7$ \\
\bottomrule
\end{tabular}
}\par\vspace{2pt}
\begin{minipage}[t]{\columnwidth}\scriptsize
Root-only controls share the victim's class, seed, and training routine. GossipCop: accuracy and C1 of the attacked victims (Table~\ref{tab:upfd}); $^{\ast}$flip rate of an independently retrained victim. The PolitiFact median-readout victim was retrained here ($77.8$ versus $77.7$ in Table~\ref{tab:robust}). The five-seed PolitiFact UPFD-SAGE values in Section~\ref{sec:reachdef} ($4.9\pm1.6$) include two further seeds.
\end{minipage}
\end{table}

Two observations follow. First, UPFD-GCN's retrained C1 ($\rcGCNC\pm\rcGCNCsd$; per seed $2.7$, $7.7$, $6.8$) lies at the threshold, like UPFD-SAGE's, whereas UPFD-GAT ignores its user channel ($\rcGATC\pm\rcGATCsd$). Second, every bounded-readout model on PolitiFact has a retrained C1 between $\rcBndLo$ and $\rcBndHi$ points: it is no more accurate than the root-only control. Their robustness in Table~\ref{tab:robust} therefore comes with, and is explained by, not using the user channel. On GossipCop, the mean-readout model of Table~\ref{tab:readout} keeps a retrained C1 of $\rcGCmean$ points against the same controls.

For the mean-readout model, the script estimates $M$ from the largest absolute node representation on training data, averages $q=1/|V|$ over test cascades, propagates the pooled bound through the pooled block of the first post-pooling layer (spectral norm; ReLU is $1$-Lipschitz), and divides by the class-centroid separation in the unstandardized penultimate space. The resulting training-scale diagnostics are $0.5$ ($B{=}0.1$) and $1.1$ ($B{=}0.3$) on PolitiFact, and $8.3$ and $16.8$ on GossipCop. They are not certified test-time bounds: $M$ is an empirical training maximum, $q$ is averaged, and $B$ is nominal, whereas attacks use integer $k=\max(1,\mathrm{round}(B|V|))$. A formal bound requires uniform $M$ over permitted representations and each cascade's realized $k/|V|$ and $q$. We use the unstandardized space because several ReLU units are inactive on training data.

\section{Official Bi-GCN Code}
\label{app:officialbigcn}
We cloned the authors' repository (TianBian95/BiGCN, commit \texttt{5779f2c}) and generated its Twitter15/16 graphs with its own preprocessing script. We ran \texttt{model/Twitter/BiGCN\_Twitter.py} for two full-data iterations of its five-fold cross-validation, a limited reference rather than a reproduction of the published $100$-iteration average. The second iteration ran on Windows with Python~3.13, PyTorch~2.15, and PyG~2.8.1 (CPU); \texttt{num\_workers=0} was used for Windows process compatibility. Model, data, folds, and hyperparameters were unchanged. The compatibility patch also replaces \texttt{torch\_scatter.scatter\_mean} with the equivalent PyG \texttt{scatter}, updates the \texttt{DataLoader} import, replaces \texttt{np.Inf} with \texttt{np.inf}, and runs graph generation single-threaded; it is recorded in \texttt{r34\_patch\_official\_bigcn.sh}. The two four-class test accuracies were $82.7\%$ and $82.4\%$ on Twitter15 and $85.0\%$ and $86.5\%$ on Twitter16, giving descriptive two-run means of $82.6\%$ and $85.7\%$, against $88.6\%$ and $88.0\%$ in the original paper. The released protocol also uses the test fold for early stopping, which biases its estimate upward. Our reimplementation, trained on the binary MERGED task with a separate validation split, scores $81.1\%$ on Twitter15. Per-class F1s, run times and both iterations are in the \texttt{r34\_official\_bigcn\_*} logs.

\section{Survey of Robustness Evaluation Protocols}
\label{app:survey}
Table~\ref{tab:survey} summarizes sixteen studies that attack, defend, or evaluate the robustness of graph-based misinformation detectors. For each, we record the role of the study (by its primary contribution), the channel that the adversary (or the augmentation) perturbs, and the victim graph family. Entries were compiled from the published papers; a dash indicates that the information is not applicable. Two patterns stand out. First, attacks that report high success manipulate node \emph{content} (generated replies, cloned post features, optimized trigger features, or the histories of recruited accounts) rather than topology alone. Second, the studies rarely measure how much the perturbed channel contributes to clean accuracy before drawing conclusions about it. The closest protocol is the ablation of Karn and Jensen~\cite{karn2025impact}, which plays the role of condition~C1 in our audit; none of the surveyed studies reports a reachability measurement analogous to C2.

\begin{table*}[!t]
\caption{Survey of robustness studies on graph-based misinformation detectors. Role: A = attack, D = defense, E = evaluation study.}
\label{tab:survey}
\centering\footnotesize
\renewcommand{\arraystretch}{1.12}
\begin{tabular}{@{}l l c p{6.4cm} p{4.6cm}@{}}
\toprule
Study & Venue & Role & Perturbed channel & Victim graph / detector \\
\midrule
MALCOM~\cite{le2020malcom} & ICDM'20 & A & Text: generated malicious comments & Comment-aware text detectors \\
GSAL~\cite{yang2020gsal} & IJCAI'20 & D & Topology: adversarial edge perturbations in training & Propagation graph \\
Pelrine \emph{et al.}~\cite{pelrine2021surprising} & WWW'21 & E & -- (simple text baselines vs.\ graph models) & Text and graph detectors \\
GACL~\cite{sun2022gacl} & WWW'22 & D & Representation: adversarial feature transformation & Conversation threads (GCN) \\
ACLR~\cite{lin2022aclr} & NAACL-F'22 & D & Representation: worst-case event-level perturbation & Propagation trees, low-resource \\
Wang \emph{et al.}~\cite{wang2023attacking} & WWW'23 & A & Topology via controlled accounts (own histories kept) & User--post bipartite graph \\
Chang \emph{et al.}~\cite{chang2023beyond} & EMNLP'23 & A/D & Text + node: white-box generated reply attached to source & Bi-directional GCN (BiTGN) \\
RAGCL~\cite{cui2024ragcl} & AAAI'24 & D & Node drop, attribute mask, edge drop (augmentation) & Rumor propagation trees \\
AGAD~\cite{zhang2024agad} & PLoS ONE'24 & D & Representation: perturbations simulating malicious comments & Propagation graph (GAT) \\
HMIA-LLM~\cite{luo2024hmia} & WWW'24 & A & Text + node: LLM-generated injected messages, black-box & Message propagation trees \\
GAFSI~\cite{zhu2024gafsi} & IJCAI'24 & A & Node + edge: recruited users, posts with cloned features & Several graph types \\
Liu \emph{et al.}~\cite{liu2024rumor} & arXiv'24 & D & Detector evaluated against greedy graph, comment, and joint attacks & User correlation + propagation tree \\
IBAttack~\cite{jin2025backdoor} & AAAI'25 & A & Trigger nodes with optimized features (backdoor) & Rumor propagation trees \\
SINCon~\cite{zhang2025sincon} & ACL'25 & D & Defends against LLM message injection & BiGCN, GACL, GARD \\
SI2AF~\cite{zeng2025robustness} & KDD'25 & A/E & Topology via controlled accounts & User--post bipartite graph \\
Karn and Jensen~\cite{karn2025impact} & arXiv'25 & E & Edge randomization and feature shuffling (ablation) & UPFD PolitiFact / GossipCop \\
\midrule
This work & -- & A/E & Topology, injected-user features; C1/C2 audit & UPFD-SAGE/GCN/GAT; max/mean/median/trimmed readouts; Bi-GCN \\
\bottomrule
\end{tabular}
\end{table*}

\section{Human-Review Budget Evaluation}
\label{app:review}

Because review queues are set by capacity and calibration rather than a fixed threshold, a single $\tau=0.90$ confident-error rate does not characterize triage. Table~\ref{tab:review} reports selective-prediction results on GossipCop over three seeds, using a $500/250/250$ train/validation/test split. Clean accuracy differs slightly from Table~\ref{tab:gossipcop}, which uses a $600/300$ split without validation.

Let $s_i=\max_k p_{ik}$ and sort items by decreasing $s_i$ into order $\pi$. At coverage $c_j=j/n$, risk is $r_j=1-j^{-1}\sum_{\ell=1}^{j}\mathbf{1}[\hat y_{\pi_\ell}=y_{\pi_\ell}]$. We report $\mathrm{AURC}=100\sum_{j=2}^{n}(r_{j-1}+r_j)/(2n)$, the trapezoidal area over these coverage points with no further normalization; lower is better.

\begin{table}[t]
\centering
\caption{Human-Review Evaluation of the Gradient-Boosting Signature Detector on UPFD/GossipCop (Mean $\pm$ s.d.\ Over Three Seeds)}
\label{tab:review}
\setlength{\tabcolsep}{2.0pt}
\begin{tabular}{lccccc}
\toprule
Cond. & Acc. & AURC & $\mathrm{CER}@.9$ & $\mathrm{CER}@\tau_{\mathrm{v}}$ & Surf@$10$ \\
\midrule
Clean & $82.0$\,\tiny$\pm.0$ & $7.82$\,\tiny$\pm.40$ & $12.9$\,\tiny$\pm.5$ & $2.7$\,\tiny$\pm2.3$ & $25.2$\,\tiny$\pm1.3$ \\
$B{=}.10$ & $81.6$\,\tiny$\pm.4$ & $7.48$\,\tiny$\pm.49$ & $12.9$\,\tiny$\pm.5$ & $2.7$\,\tiny$\pm2.3$ & $28.2$\,\tiny$\pm1.6$ \\
$B{=}.30$ & $81.6$\,\tiny$\pm.4$ & $7.74$\,\tiny$\pm.40$ & $12.9$\,\tiny$\pm.5$ & $2.7$\,\tiny$\pm2.3$ & $26.8$\,\tiny$\pm3.2$ \\
$B{=}.50$ & $79.6$\,\tiny$\pm.7$ & $8.67$\,\tiny$\pm.45$ & $13.5$\,\tiny$\pm.2$ & $2.7$\,\tiny$\pm2.3$ & $26.8$\,\tiny$\pm.2$ \\
\bottomrule
\end{tabular}\par\vspace{3pt}
\begin{minipage}[t]{\columnwidth}\footnotesize
AURC is defined in Section~\ref{sec:metrics} ($\times 100$; lower is better). Surf@$c$ is the percentage of the model's errors surfaced to a reviewer when the queue covers the $c\%$ least confident cases. $\tau_{\mathrm{val}} = 0.997 \pm 0.002$ (population s.d.; sample s.d.\ $0.003$) is selected \emph{on a held-out validation split} as the smallest threshold whose auto-actioned slice has a validation error of at most $1\%$; the $2.7\%$ in the $\mathrm{CER}@\tau_{\mathrm{v}}$ column is the resulting \emph{test} error. Its large standard deviation arises because one of the three seeds selected $\tau_{\mathrm{val}} = 1.000$, at which no item is auto-actioned; the three selected values are $1.000$, $0.995$, and $0.995$. Averaged only over the two seeds that auto-action items, the rate is about $4\%$; the three-seed mean of $2.7\%$ includes the seed with an empty auto-action slice. All $\mathrm{CER}$ values are \emph{overall} rates over the full test set, not the attacked-subset $\mathrm{CER}^{\mathrm{atk}}$ of Table~\ref{tab:gossipcop}.
\end{minipage}
\end{table}

Section~\ref{sec:review} states the two principal findings; the table provides the complete sweep. One further detail is more apparent here: the validation-derived threshold $\tau_{\mathrm{val}} = 0.997 \pm 0.002$ yields a \emph{test} confident-error rate of $2.67\%$, exceeding the $1\%$ targeted by the selection rule on the validation split. This gap reflects the ordinary cost of selecting a threshold on one split and applying it to another, and it illustrates why the split from which a reported rate is obtained should always be stated.

\section{UPFD/GossipCop: Protocol and Provenance}
\label{app:fakenewsnet}

\subsection{Data}
We use the UPFD~\cite{dou2021user} GossipCop release with \texttt{feature=profile}, comprising $5{,}464$ graphs ($1{,}092$/$546$/$3{,}826$ train/validation/test). Timestamps are obtained from the accompanying node-to-time mapping; root news nodes carry no timestamp, and we impute the earliest observed retweet. Account age is derived from profile dimension~7 (months since 2006, converted to days), and the follower ratio from dimension~2 divided by dimension~3. Cascades are capped at $200$ nodes, and $600$ training and $300$ test cascades are used over five seeds.

\subsection{Victim, Attack, and Defense}
The victim is a gradient-boosting classifier ($150$ trees, depth~$4$) over $\psi(\mathcal{G})$ only. \textsc{Mimic} inserts explicit graph nodes whose profile attributes are \emph{sampled} from the organic prior, i.e., constructed rather than harvested, under the recalibrated ceiling, after which $\psi$ is recomputed from the modified graph. No feature vector is translated directly; the attack always operates on the graph. On real forgeries at $B{=}0.3$, the undefended $\mathrm{CER}^{\mathrm{atk}}$ is $0.1\%$ (Section~\ref{sec:gossipcop}).

\section{Details of the Feature-Aware and Audit Experiments}
\label{app:newexp}

\subsection{Environment and Reproduction Check}
The feature-aware, transfer, and readout experiments were run on CPU (two cores, Python~3.13, PyTorch~2.15, PyTorch Geometric~2.8.1), with the package versions of the accompanying \texttt{requirements.txt}. Two later checks ran on a second CPU machine (Python~3.10, PyTorch~2.14.1, PyTorch Geometric~2.8.1): the surrogate without training-split data (Section~\ref{app:disjoint}) and the PolitiFact root-only controls of Table~\ref{tab:c1retrain}, whose victims reproduce the clean accuracies of the original runs. Before running new experiments, we re-executed the original Twitter15 benchmark at seed~0 in this environment. Our Bi-GCN reimplementation (binary task; not the official code of Section~\ref{app:officialbigcn}) reached $79.2\%$ clean accuracy (originally $78.0\%$) with $165$ attackable cascades (originally $169$), and \textsc{Amplify} succeeded on $0.6\%$ of targets in both runs. The $1.2$-point difference, attributable to library-version nondeterminism, is within the seed-to-seed standard deviation of the Twitter15 accuracy in Table~\ref{tab:asr} ($\pm\bgFifteenAccSd$ points).

\subsection{UPFD Victims, Pools, and Subsets}
UPFD-SAGE follows the GNN-FakeNews reference implementation with \texttt{concat=True}: one SAGEConv layer ($300 \to 128$) over the undirected propagation tree, global max pooling, concatenation with a linear projection of the news (root) embedding, and a two-layer classifier, trained for $35$ epochs with Adam (learning rate $0.01$, weight decay $0.01$, batch size $128$), selecting the epoch with the best validation accuracy. UPFD-GCN replaces SAGEConv with GCNConv, and the mean-readout variant replaces global max pooling with global mean pooling. The generic account pool $\mathcal{P}_{\mathrm{gen}}$ contains the $62{,}390$ user nodes of the training graphs, and the real-engager pool $\mathcal{P}_{\mathrm{real}}$ the $42{,}609$ user nodes of training graphs labeled real. \textsc{Camo-Tr} and \textsc{Camo-WB} evaluate $m=32$ candidates per step. \textsc{Mimic} is evaluated on a fixed random subset of $150$ attackable cascades per seed, and the greedy arms on $200$; all other arms use every attackable cascade. Seeds fix the victim initialization, the surrogate initialization (seed${}+100$), and the attack randomness.

\subsection{Bi-GCN Feature-Aware Attacks}
On Twitter15/16, the credible-reply pool contains the non-zero bag-of-words rows of replies in non-rumor and true training cascades. \textsc{Camo} attaches $k=\max(1,\mathrm{round}(B|V|))$ such replies to the source post; \textsc{Camo-WB} selects each reply among $24$ candidates by the victim's loss on the credible label and is evaluated on $40$ random attackable cascades per seed.

\subsection{Transfer in Both Directions}
Table~\ref{tab:transfergcn} reports the transfer study for both victim--surrogate pairs.

\begin{table*}[t]
\centering
\caption{Black-Box Transfer of Feature-Aware Forgery on UPFD/GossipCop: ASR and $\mathrm{CER}^{\mathrm{atk}}@0.9$ (\%), Mean $\pm$ s.d.\ Over Three Seeds}
\label{tab:transfergcn}
\begin{tabular}{@{}llcccccc@{}}
\toprule
& & \multicolumn{2}{c}{$B=0.1$} & \multicolumn{2}{c}{$B=0.3$} & \multicolumn{2}{c}{$B=0.5$} \\
\cmidrule(lr){3-4}\cmidrule(lr){5-6}\cmidrule(lr){7-8}
Victim $\leftarrow$ surrogate & Attack & ASR & CER$^{\mathrm{atk}}$ & ASR & CER$^{\mathrm{atk}}$ & ASR & CER$^{\mathrm{atk}}$ \\
\midrule
\multirow{3}{*}{SAGE $\leftarrow$ GCN} & \textsc{Camo} & $12.5\pm9.2$ & $3.8\pm4.1$ & $30.3\pm12.3$ & $13.0\pm5.1$ & $42.3\pm12.8$ & $19.2\pm7.4$ \\
 & \textsc{Camo-Tr} & $76.3\pm14.3$ & $55.5\pm10.1$ & $93.2\pm4.1$ & $79.0\pm8.6$ & $94.7\pm3.8$ & $84.3\pm7.7$ \\
 & \textsc{Camo-WB} & $78.0\pm13.8$ & $56.0\pm10.1$ & $95.7\pm2.7$ & $81.2\pm10.1$ & $97.2\pm2.0$ & $85.7\pm7.9$ \\
\midrule
\multirow{3}{*}{GCN $\leftarrow$ SAGE} & \textsc{Camo} & $5.7\pm0.6$ & $0.2\pm0.2$ & $23.5\pm3.7$ & $3.3\pm0.8$ & $34.7\pm3.3$ & $11.3\pm0.6$ \\
 & \textsc{Camo-Tr} & $57.7\pm7.0$ & $23.2\pm2.1$ & $85.3\pm1.3$ & $61.0\pm2.2$ & $93.7\pm0.6$ & $78.2\pm0.8$ \\
 & \textsc{Camo-WB} & $63.7\pm3.9$ & $29.2\pm2.7$ & $90.8\pm2.3$ & $72.8\pm2.9$ & $97.0\pm0.8$ & $86.5\pm1.9$ \\
\bottomrule
\end{tabular}
\par\vspace{3pt}
\begin{minipage}[t]{\textwidth}\footnotesize
$200$ attackable cascades per seed (a random subset of the cascades used in Table~\ref{tab:upfd}, which evaluates \textsc{Camo} on all attackable cascades; the \textsc{Camo} rows of the two tables therefore differ within sampling error). \textsc{Camo} draws real-news engagers at random; \textsc{Camo-Tr} selects them with the surrogate, which is trained by the attacker on the public training split with a different architecture and seed; \textsc{Camo-WB} selects them with the victim.
\end{minipage}
\end{table*}

\subsection{Data Splits and Leakage Control}
Quantities used to construct attacks or defenses (class centroids, scaling vectors, account pools, attribute priors, the ceiling $\eta$ where enforceable, model weights) are estimated on the training split. The exceptions are the unlabeled \textsc{Camo-Tr-U} pool, drawn from validation-split news (account overlap cannot be checked), and the validation-trained surrogates of Section~\ref{app:disjoint}. No statistic is fitted on pooled training and test data, and validation-derived thresholds are never re-derived under attack. Two residual confounds qualify the interpretation: \emph{(i)} the $\psi$-space reachability grid regresses attack success on a ratio measured on the same cascades; and \emph{(ii)} $\eta$ is enforced as a training percentile on GossipCop, as a constant on the surrogate, and not at all on Twitter15/16.

\subsection{Surrogate Trained Without the Victim's Training Split}
\label{app:disjoint}
In Table~\ref{tab:transfergcn}, the \textsc{Camo-Tr} surrogate shares the victim's training split. Script \texttt{r36\_disjoint\_surrogate.py} instead trains a UPFD-GCN surrogate $S_{\mathrm{val}}$ on $80\%$ of the validation-split graphs ($437$ news items) and selects its epoch on the remaining $109$; no training-split graph is used. Accounts are selected from an unlabeled pool $\mathcal{P}_{\mathrm{val}}$ of all $30{,}245$ user nodes of validation-split graphs. The victim is the UPFD-SAGE detector of Section~\ref{sec:fa}, which selects its epoch on the validation split, so ``disjoint'' means only that the surrogate uses no graph from the victim's training split. Each seed uses the $200$ targets of Table~\ref{tab:transfergcn}; Table~\ref{tab:disjoint} reports four arms.

\begin{table}[!t]
\caption{Surrogate Trained Without the Victim's Training Split, UPFD/GossipCop: ASR and $\mathrm{CER}^{\mathrm{atk}}@0.9$ (\%), Mean $\pm$ s.d.\ Over Three Seeds ($200$ Targets per Seed)}
\label{tab:disjoint}
\centering\footnotesize
\setlength{\tabcolsep}{2.5pt}
\resizebox{\columnwidth}{!}{\begin{tabular}{@{}lcccc@{}}
\toprule
& \multicolumn{2}{c}{$B=0.1$} & \multicolumn{2}{c}{$B=0.3$} \\
\cmidrule(lr){2-3}\cmidrule(lr){4-5}
Surrogate data / pool & ASR & CER$^{\mathrm{atk}}$ & ASR & CER$^{\mathrm{atk}}$ \\
\midrule
none (random) / $\mathcal{P}_{\mathrm{val}}$ & $10.2\pm1.7$ & $2.3\pm1.5$ & $21.5\pm6.5$ & $4.8\pm1.4$ \\
train / $\mathcal{P}_{\mathrm{real}}$ (original) & $79.3\pm8.8$ & $49.8\pm6.2$ & $92.7\pm4.5$ & $75.5\pm4.8$ \\
train / $\mathcal{P}_{\mathrm{val}}$ & $71.2\pm10.6$ & $41.0\pm5.0$ & $89.0\pm3.9$ & $66.3\pm5.2$ \\
validation / $\mathcal{P}_{\mathrm{val}}$ (no training split) & $70.8\pm11.8$ & $38.3\pm2.5$ & $87.3\pm5.6$ & $59.8\pm0.9$ \\
\bottomrule
\end{tabular}}\par\vspace{3pt}
\begin{minipage}[t]{\columnwidth}\footnotesize
Victim clean accuracy $95.7$--$96.3\%$; surrogate test accuracy $95.9$--$96.0\%$ (training split) and $94.7$--$95.1\%$ (validation split).
\end{minipage}
\end{table}

Without training-split data, the attack succeeds on $70.8\%$ of targets at $B{=}0.1$, against $10.2\%$ for random insertion from the same pool ($425/600$ versus $61/600$; one-sided Fisher exact test, $p<10^{-100}$). Replacing the training-split surrogate by $S_{\mathrm{val}}$ changes success by less than two points ($p=0.95$ at $B{=}0.1$ and $0.42$ at $B{=}0.3$, two-sided); the drop from the original setting comes from the unlabeled pool. Confident errors fall more than ASR ($38.3$ versus $49.8\%$ at $B{=}0.1$). The original-setting row, re-run on the second machine (PyTorch~2.14.1), agrees with Table~\ref{tab:transfergcn} within seed variation ($79.3\pm8.8$ versus $76.3\pm14.3$) but not bit for bit.

In a full-target sensitivity, script \texttt{r35\_gossipcop\_val\_surrogate.py} fits the surrogate on the whole labeled validation split, stops early on the training split, and uses the same pool: over $\rValSeeds$ seeds and $\rValN$ seed--target observations, ASR is $\rValValAsrOne\%$ ($B{=}0.1$) and $\rValValAsrThree\%$ ($B{=}0.3$), against $\rValTrainAsrOne\%$ and $\rValTrainAsrThree\%$ with the training-split surrogate and $\rValRandAsrOne\%$ and $\rValRandAsrThree\%$ for random insertion. Its surrogate uses labels of the news items that supply the pool, so this is not an independent-pool test.

\section{Surrogate: Critical Budget and Random Control}
\label{app:bcrit}

\subsection{Critical-Budget Estimator}
Let $\Delta_{\mathrm{conf}}(B)$ denote the confidence shift at budget $B$ and define $B_{\mathrm{crit}} = \inf\{B : \Delta_{\mathrm{conf}}(B) > 0\}$. Because $\Delta_{\mathrm{conf}}$ is measured on a finite grid $B_1<\dots<B_m$, we take the first upcrossing, i.e., the smallest $j$ with $d_{j-1}\le 0<d_j$ where $d_j=\Delta_{\mathrm{conf}}(B_j)$, and interpolate linearly:
\begin{equation}
\widehat{B}_{\mathrm{crit}} = B_{j-1} + (B_j-B_{j-1})\,\frac{-d_{j-1}}{d_j-d_{j-1}} .
\end{equation}
If no upcrossing occurs, the estimate is right-censored and reported as ${>}B_m$. Uncertainty is quantified by a nonparametric bootstrap over test cascades ($2{,}000$ replicates, each recomputing the whole curve) and reported as a percentile interval over the uncensored replicates together with the censoring rate.

\begin{figure}[t]
\centering
\resizebox{\columnwidth}{!}{\begin{tikzpicture}[x=1mm,y=1mm,font=\sffamily,
  ax/.style={draw=cInk!75, line width=0.5pt},
  tick/.style={font=\sffamily\tiny, text=cMuted},
  micro/.style={font=\sffamily\tiny, text=cMuted}]
\fill[cOut!8] (0,25.50) rectangle (58.0,34.0);
\draw[cMuted!70, line width=0.5pt, dash pattern=on 1mm off 0.8mm] (0,25.50) -- (58.0,25.50);
\node[micro, text=cOut, anchor=north west] at (1.5,33.4) {$\Delta_{\mathrm{conf}}>0$: errors auto-actioned};
\draw[ax] (0,0) -- (60.0,0);
\draw[ax] (0,0) -- (0,36.0);
\foreach \v/\x in {0/0, 0.2/21.09, 0.4/42.18}{
  \draw[ax] (\x,0) -- (\x,-0.8); \node[tick, anchor=north] at (\x,-1.1) {\v};}
\foreach \v/\y in {{$-0.3$}/0, {$-0.1$}/17, {$+0.1$}/34}{
  \draw[ax] (0,\y) -- (-0.8,\y); \node[tick, anchor=east] at (-1.1,\y) {\v};}
\node[tick, anchor=north] at (29.0,-4.2) {attack budget $B$};
\node[tick, rotate=90, anchor=south] at (-7.6,17.0) {$\Delta_{\mathrm{conf}}$};
\draw[cGraph, line width=0.9pt] plot coordinates {(0.00,25.50) (5.27,5.31) (10.55,9.32) (15.82,14.81) (21.09,22.03) (26.36,25.85) (31.63,27.84) (42.18,28.86) (52.73,29.09)};
\draw[cMem, line width=0.9pt] plot coordinates {(0.00,25.50) (5.27,1.75) (10.55,20.34) (15.82,20.26) (21.09,19.91) (26.36,23.52) (31.63,24.28) (42.18,26.22) (52.73,26.47)};
\draw[cTok, line width=0.9pt] plot coordinates {(0.00,25.50) (5.27,12.93) (10.55,13.40) (15.82,19.40) (21.09,24.86) (26.36,25.82) (31.63,26.99) (42.18,27.35) (52.73,27.53)};
\draw[cMem, line width=1.6pt, opacity=0.35] (10.40,25.50) -- (48.63,25.50);
\draw[cTok, line width=1.6pt, opacity=0.35] (19.40,25.50) -- (37.91,25.50);
\draw[cGraph, line width=1.6pt, opacity=0.35] (22.69,25.50) -- (29.82,25.50);
\fill[cMem] (38.26,25.50) circle (0.75);
\fill[cTok] (24.61,25.50) circle (0.75);
\fill[cGraph] (25.89,25.50) circle (0.75);
\draw[cGraph, line width=0.9pt] (34,11.0) -- (38,11.0);
\node[micro, anchor=west] at (38.8,11.0) {logistic\ \ $0.25$ {\scriptsize[.22,.28]}};
\draw[cMem, line width=0.9pt] (34,7.0) -- (38,7.0);
\node[micro, anchor=west] at (38.8,7.0) {rand.\,forest\ \ $0.36$ {\scriptsize[.10,.46]}};
\draw[cTok, line width=0.9pt] (34,3.0) -- (38,3.0);
\node[micro, anchor=west] at (38.8,3.0) {$k$-NN\ \ $0.23$ {\scriptsize[.18,.36]}};
\end{tikzpicture}}
\caption{Confidence shift $\Delta_{\mathrm{conf}}$ versus budget on the surrogate for logistic regression and a random forest. Dots mark the interpolated zero crossings and bars the $95\%$ bootstrap intervals; $7.8\%$ of the random-forest replicates do not cross on this grid.}
\label{fig:bcrit}
\end{figure}
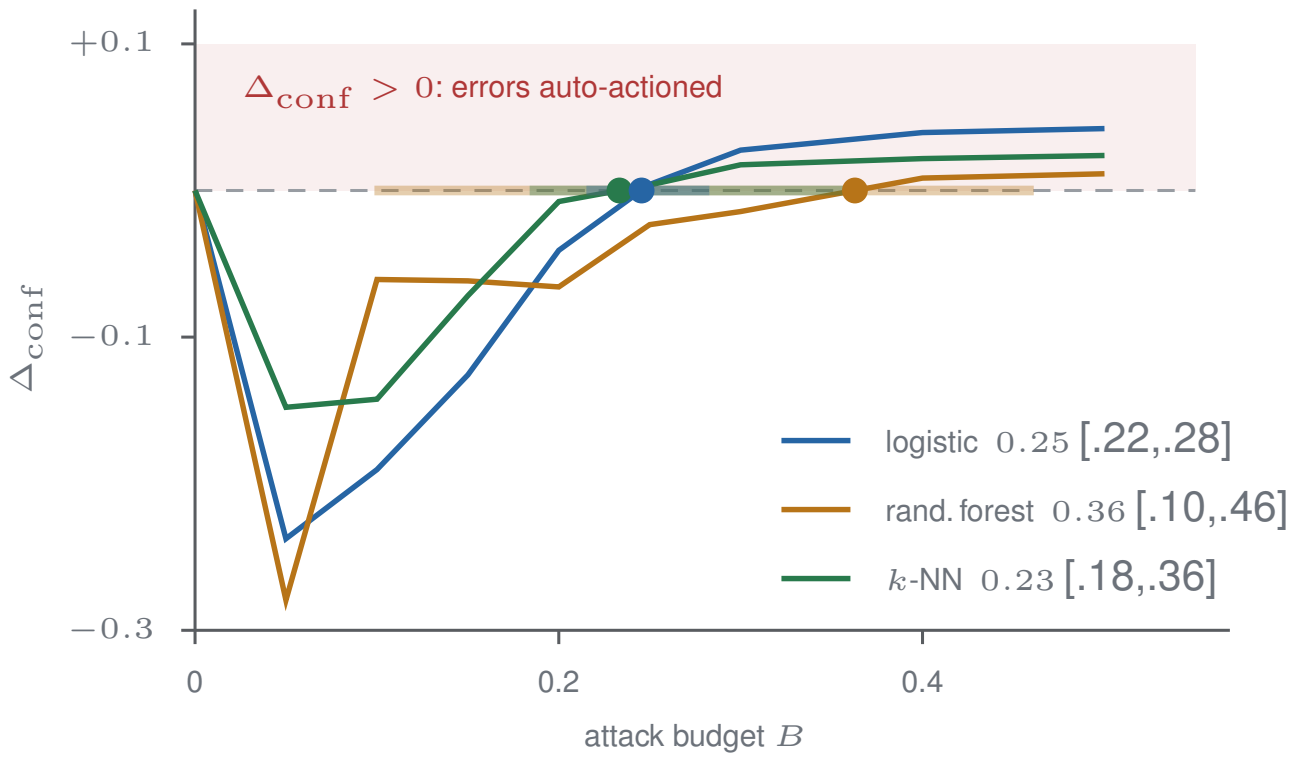

Below $B_{\mathrm{crit}}$, forged cascades cross the boundary only marginally; above it, errors are auto-actioned. We therefore claim only the transition's \emph{location}. On a nine-point grid, estimates are $0.25$ $[0.22,0.28]$ for logistic regression and $0.36$ $[0.10,0.46]$ for a random forest; the intervals overlap (Fig.~\ref{fig:bcrit}). Across five independent draws (\texttt{r35\_bcrit\_draws.py}; draw~0 reproduces these estimates), logistic regression gives $\widehat B_{\mathrm{crit}}=0.262\pm0.039$ (range $0.202$--$0.322$); the random forest crosses on four draws, with $0.299\pm0.039$ ($0.263$--$0.363$). The estimate in Section~\ref{sec:surr} lies within the logistic range. These estimates apply only to the surrogate.

\subsection{Random Versus Adversarial Insertion}
Table~\ref{tab:randvsadv} compares forgery with budget-matched random insertion on the surrogate. At $B{=}0.2$, random insertion costs $20.8$ accuracy points against $47.1$ for forgery, with confident errors of $4.3\%$ versus $35.0\%$; by $B{=}0.5$, the accuracy gap has closed ($51.8$ versus $50.7\%$) but the confident-error gap remains ($30.0$ versus $49.0\%$). With one perturbation seed shared by all cascades, random insertion would appear far less damaging at $B{=}0.3$ ($88.3$ versus $61.3\%$ accuracy).

\begin{table}[t]
\centering
\caption{Accuracy and $\mathrm{CER}@0.9$ (\%) Under Forgery and Budget-Matched Random Insertion on the Surrogate (Five Generator Draws)}
\label{tab:randvsadv}
\setlength{\tabcolsep}{3.0pt}
\begin{tabular}{lcccc}
\toprule
& \multicolumn{2}{c}{Accuracy} & \multicolumn{2}{c}{$\mathrm{CER}@.9$} \\
\cmidrule(lr){2-3}\cmidrule(lr){4-5}
$B$ & \textsc{Mimic} & Rand.\ ins. & \textsc{Mimic} & Rand.\ ins. \\
\midrule
Clean & \multicolumn{2}{c}{$98.8\pm0.8$} & \multicolumn{2}{c}{$0.2\pm0.4$} \\
\midrule
0.10 & $75.7\pm7.2$ & $92.5\pm4.3$ & $6.7\pm6.0$ & $1.0\pm0.7$ \\
0.20 & $51.7\pm4.8$ & $78.0\pm4.7$ & $35.0\pm8.7$ & $4.3\pm2.2$ \\
0.30 & $50.7\pm4.4$ & $61.3\pm4.8$ & $48.8\pm4.6$ & $11.0\pm4.8$ \\
0.50 & $50.7\pm4.4$ & $51.8\pm4.6$ & $49.0\pm4.5$ & $30.0\pm8.2$ \\
\bottomrule
\end{tabular}
\end{table}


\end{document}